\documentclass{aa}  

\usepackage{natbib}
\bibpunct{(}{)}{;}{a}{}{,} 

\usepackage{graphicx}
\usepackage{txfonts}
\usepackage{hyperref}
\usepackage{xcolor}
\usepackage{graphicx}
\usepackage{txfonts}
\usepackage{lipsum}
\usepackage{subcaption}                                    
\usepackage{lscape}                                  
\usepackage{placeins}

\newcommand{\orcit}[1]{\protect\href{https://orcid.org/#1}{\protect\includegraphics[width=8pt]{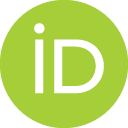}}}

\def\gaia{\textit{Gaia}\xspace}
\def\wise{\textit{WISE}\xspace}
\def\gmag{$G$\xspace}
\def\gbp{\mbox{$G_{\rm BP}$}\xspace}
\def\grp{\mbox{$G_{\rm RP}$}\xspace}

\usepackage{color}
\usepackage[normalem]{ulem}

\begin{document}

   \title{\gaia Data Release 4: The second \gaia catalogue of variable active galactic nuclei}

\author{Maria I.~Carnerero\orcit{0000-0001-5843-5515}\inst{\ref{inst-it-to}}
\and
Claudia M.~Raiteri\orcit{0000-0003-1784-2784}\inst{\ref{inst-it-to}}
\and 
Elisa Distefano\orcit{0000-0002-2448-2513}\inst{\ref{inst-it-ca}}
\and
Lorenzo~Rimoldini\orcit{0000-0002-0306-585X}\inst{\ref{inst-ch-eco}}
\and
Marc~Audard\orcit{0000-0003-4721-034X}\inst{\ref{inst-ch-obs}}
\and
Claude~Chaudet\orcit{0000-0003-2535-0202}\inst{\ref{inst-ch-eco}}
\and
Nicholas~Chornay\orcit{0000-0002-8767-3907}\inst{\ref{inst-ch-eco}}
\and
Berry~Holl\orcit{0000-0001-6220-3266}\inst{\ref{inst-ch-eco},\ref{inst-ch-obs}}
\and
Gr\'{e}gory~Jevardat~de~Fombelle\inst{\ref{inst-ch-eco}}
\and 
Nami~Mowlavi\orcit{0000-0003-1578-6993}\inst{\ref{inst-ch-eco},\ref{inst-ch-obs}}
\and
Krzysztof~Nienartowicz\orcit{0000-0001-5415-0547}\inst{\ref{inst-ch-sed}}
\and
Panagiotis~Gavras\orcit{0000-0002-4383-4836}\inst{\ref{inst-es-rhea}}
\and
Pedro~García-Lario\orcit{0000-0003-4039-8212}\inst{\ref{inst-es-ma}}
\and
Dafydd W.~Evans\orcit{0000-0002-6685-5998}\inst{\ref{inst-uk-ca}}
\and
Marco~Riello\orcit{0000-0002-3134-0935}\inst{\ref{inst-uk-ca}}
\and
Laurent~Eyer\orcit{0000-0002-0182-8040}\inst{\ref{inst-ch-obs}}
}

   \institute{
INAF - Osservatorio Astrofisico di Torino, Via Osservatorio 20, I-10025 Pino Torinese, Italy\label{inst-it-to} \\
\email{maria.carnerero@inaf.it, claudia.raiteri@inaf.it}
\and
INAF - Osservatorio Astrofisico di Catania, Via S. Sofia, 78, I-95123 Catania, Italy\label{inst-it-ca}
\and
Department of Astronomy, University of Geneva, Chemin d'Ecogia 16, CH-1290 Versoix, Switzerland\label{inst-ch-eco}
\and
Department of Astronomy, University of Geneva, Chemin Pegasi 51, CH-1290 Versoix, Switzerland\label{inst-ch-obs}
\and 
Sednai Sàrl, Geneva, Switzerland\label{inst-ch-sed}
\and
Starion for European Space Agency (ESA), Camino bajo del Castillo, s/n, Urbanizacion Villafranca del Castillo, Villanueva de la Cañada, E-28692 Madrid, Spain\label{inst-es-rhea}
\and
European Space Agency (ESA), European Space Astronomy Centre (ESAC), Camino bajo del Castillo, s/n, Urbanización Villafranca del Castillo, Villanueva de la Cañada E-28692, Madrid, Spain\label{inst-es-ma}
\and
Institute of Astronomy, University of Cambridge, Madingley Road,
Cambridge CB3 0HA, UK\label{inst-uk-ca}
}
   \date{}

  \abstract
   {\gaia Data Release 4 provides a huge amount of data products derived from the satellite all-sky observations over a time span of 66 months.}
   {Starting from an initial sample of more than eight million variable candidates selected by the \gaia variability classification module, our objective was to identify the population of variable active galactic nuclei (AGNs).} 
   {The first step was to select objects with at least 20 observing epochs (distinct Julian days) and with defined values for a set of four mandatory parameters, which were used to estimate their membership score. The selection procedure then involved a series of subsequent cuts driven by the properties of the \gaia Celestial Reference Frame 4 (\gaia-CRF4) sample, which was used as a reference. These cuts included filtering of variability properties, environment, and astrometric parameters.}
   {The final sample of variable AGNs (GLEAN2) contains 1\,966\,371 objects. A subsample of 317\,494 sources (CANOE2) is not included in the \gaia-CRF4 sample, and 71\,686 objects are not present in the main AGN catalogues and are likely new candidates. 
   The CANOE2 sources, and especially the new candidates, are mostly very faint objects, with $G \geq 20$. The completeness of the GLEAN2 sample with respect to the \gaia-CRF4 one is about 89\%, while the purity is roughly estimated to be around 90\%.
   Validation of our sources comes from their position in the sky, which leaves most of the Galactic plane and Magellanic Clouds empty; the distributions of the astrometric parameters, which strictly follow those of the \gaia-CRF4 sample; and the values of their optical, near-infrared, and infrared colour indices. A cross-match with radio catalogues showed that the radio counterparts of our sources are mainly compact radio-loud objects. The CANOE2 objects observed by eROSITA, and especially the new variable AGN candidates, are associated with faint X-ray sources. The second \gaia catalogue of variable AGNs also includes, for each source, the values of 20 additional variability parameters that are commonly used for machine learning applications.}
   {}
   

 \maketitle
  \nolinenumbers
\section{Introduction}

Active galactic nuclei (AGNs) are the brightest persistent sources in the Universe. They are powered by the accretion of matter onto a supermassive black hole with mass from millions to tens of billions solar masses.

Several catalogues of AGNs are available, and they include sources that have been identified in different ways.
Large samples of spectroscopically confirmed quasars were published by \citet{lyke2020} based on data from the Sloan Digital Sky Survey (SDSS), by \citet{juneau2026} using data from the Dark Energy Spectroscopic Instrument (DESI),
and by \citet{yao2019} with data from the Large Sky Area Multi-object Fiber Spectroscopic Telescope (LAMOST).
Some catalogues have been created by exploiting the infrared properties of AGNs inferred from observations of the Wide-field Infrared Survey Explorer \citep[\wise;][]{wright2010} together with data in other bands \citep{secrest2015,assef2018,shu2019,nakoneczny2025}.
In particular, the QZO catalogue by \citet{nakoneczny2025} also used machine learning techniques applied to the light curves of the Zwicky Transient Facility (ZTF) sky survey, therefore taking advantage of the variability features of these objects.
Identification, classification, and characterisation of AGNs with X-ray data from the extended ROentgen Survey with an Imaging Telescope Array (eROSITA) was presented by \citet{salvato2025} based on the first survey (eRASS1), while  \citet{ramos2026} delivered catalogues from the first three satellite surveys (eRASS:3).
Other catalogues represent a compilation of AGNs from other works \citep{flesch2023,souchay2024,klioner2026}.

\gaia Data Release 4\footnote{\url{https://www.cosmos.esa.int/web/gaia/dr4}} (DR4) contains
data acquired by the spacecraft from July 2014 to January 2020. It includes time series obtained by epoch photometry in three bands (\gmag, \gbp, and \grp), astrometry, spectroscopy, and radial velocity. 
Although \gaia was conceived mainly to obtain a 3D picture of the Milky Way, its scanning of the entire sky has proved to be a gold mine for extragalactic research in general and for the selection of quasars in particular  \citep{bailer2023,storey2024}.
Data from \gaia Data Release 3 (DR3) were used by \citet[][hereafter Paper I]{carnerero2023} to select the first \gaia catalogue of variable AGNs.
This catalogue contains 872~228 objects, and more than 21~735 of them were new identifications.
In this paper, we follow a similar selection procedure as in Paper I to obtain a second catalogue of variable AGNs based exclusively on \gaia DR4 data.
For each object in the final catalogue, we publish the values of five parameters used for the selection as well as those of 20 additional variability features for characterisation and machine learning classification studies.

The paper is structured in the following way: In Sect.~2 we describe the Specific Object Study module for AGN (SOS-AGN), which performed an initial skimming of the variable sources obtained by an upstream classifier. The series of filters applied in the subsequent selection procedure are described in Sect.~3. In Sect.~4 and 5 we estimate the completeness and purity of our sample, respectively, and in Sect.~6 we present some sample properties based on \gaia DR4 data. A broadband multi-wavelength characterisation of our sources is performed in Sect.~7. A discussion and our conclusions are presented in Sect.~8.
\section{The AGN variability module}

Our goal was to construct a sample of candidate variable AGNs with the highest possible level of purity. To achieve this, we used the epoch time series processed as described in \citet{audard2026b}.
We improved the performance of the SOS-AGN module already used in Paper I, which is part of the \gaia DR4 variability pipeline \citep{eyer2026} and relies on earlier data processing stages, including general variability detection (GVD) and subsequent classification. The GVD step initially selected variable sources by means of classifiers \citep{gavras2026}. Sources with a probability of at least 0.5 were considered as variable. Subsequently, these selected sources were classified using supervised learning techniques \citep{chornay2026}. All AGNs used for the training of the classifier met the variability criteria imposed by the GVD mentioned above. Filtering criteria applied to the classification outputs produced the AGN sample described in \citet{chornay2026}. These criteria are broadly consistent but less restrictive than those we adopted in SOS-AGN to obtain the variable AGN sample presented in this paper.

In Paper I, the training set for AGN classification was based primarily on \gaia-CRF3 \citep{klioner2022}, due to its high reliability and uniform coverage throughout the sky. A sample of blazars, i.e.~AGNs whose emission is dominated by the very variable Doppler-beamed non-thermal emission from a jet pointing towards the line of sight \citep[see e.g.][for a review on the multi-wavelength variability properties of blazars]{raiteri2025}, was also added to enhance the detection of these rare and peculiar objects. 

\begin{figure}
\centering
\includegraphics[width=\hsize]{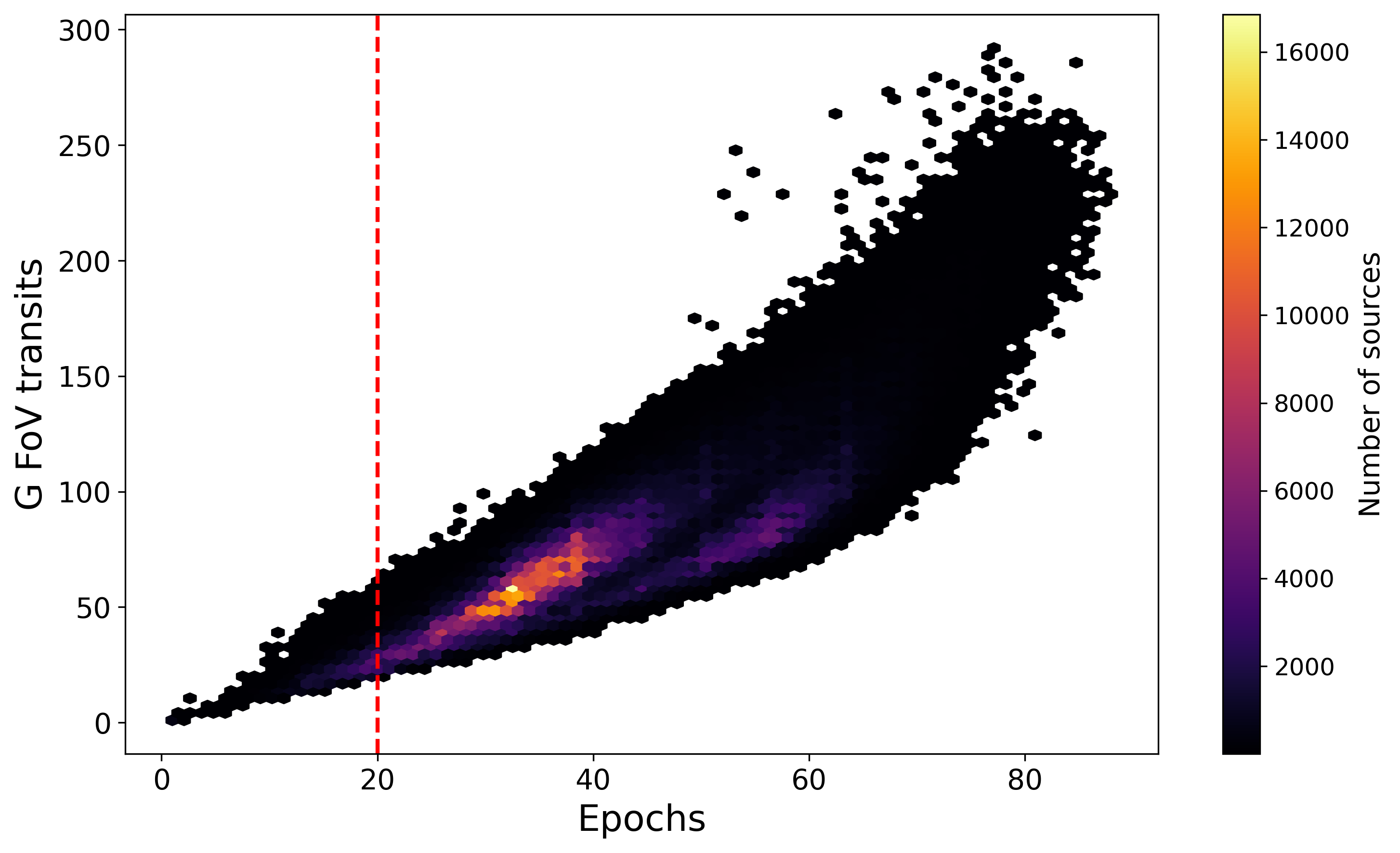}
\caption{Number of \gaia DR4 FoV transits in the \gmag band for the \gaia-CRF3 sample versus the number of epochs, defined as distinct Julian days. The figure is colour-coded according to the number of sources.}
\label{fig:epochs}
\end{figure}

In \gaia DR4, we follow the same methodology described in Paper I for the SOS-AGN processing, although with some important changes. In particular, a more stringent selection criterion on light curve sampling was introduced to perform a more reliable variability analysis. \gaia observed the same source from one to several times within 24 hours. In Paper I, we selected sources with at least 20 field-of-view (FoV) transits, while here we require observations spanning at least 20 distinct observing epochs in the \gmag-band light curve, where `epoch' stands for the 24 hours of a Julian day. This ensured a minimum sampling coverage for a reliable detection of the long-term variability of AGNs, whose brightness typically changes by some tenths of magnitude on month timescales.
Fig. \ref{fig:epochs} shows the number of DR4 FoV transits versus epochs for the reference \gaia-CRF3 sample. Light curves are also available in the \grp and \gbp bands, with smaller sampling and less precise photometry.

As in the previous release of the variable AGN catalogue, a set of mandatory metrics was defined, whose values are reported in the \gaia DR4 \texttt{vari\_agn} table. If any of these parameters could not be computed for a particular source, that source was excluded from the sample.

\subsection{\texttt{fractional\_variability\_g}}
The first mandatory parameter is the fractional variability of the flux \citep{vaughan2003} in the \gmag band, reported as \texttt{fractional\_variability\_g} in the \texttt{vari\_agn} table. The flux in the \gmag band is computed as $F = 10^{-0.4 \, (G - ZP_G)},$ where  $ZP_G \simeq 25.6237$ is the Vega zero point for the \gmag band.\footnote{We note that we used a preliminary value of $ZP_G$. The final value was then set to 25.6273 (see \url{https://www.cosmos.esa.int/web/gaia/dr4-passbands}), but this change did not affect our work.}
To reduce the impact of outliers, we adopted a modified definition of fractional variability, replacing the mean and standard deviation with more robust statistics, namely the median $\tilde{F}=10^{-0.4 \, (\tilde{G} - ZP_G)}$ ($\tilde{G}$ corresponds to \texttt{median\_mag\_g\_fov} in the \texttt{vari\_summary} table) and the median absolute deviation (MAD) 
\begin{equation}
\texttt{fractional\_variability\_g} =
\frac
{\sqrt{\rm MAD^2({\it F}) \, - <\sigma^2_{\it F}>}}
{\tilde{F}}.
\label{eq:fv}
\end{equation}
Here, $<\sigma^2_{\it F}>$ denotes the mean squared uncertainty of the flux measurements. 
The definition of the MAD in Eq.~\ref{eq:fv} includes the 1.4826 factor that accounts for the scaling with respect to the standard deviation of a normal distribution, i.e. ${\rm MAD=1.4826 \times median|F_i-\tilde{F}|}$.

We employed this robust approach to mitigate the influence of outliers, although the overall data quality has significantly improved since \gaia DR3, resulting in a substantially reduced number of outliers. In addition, we adopted a dedicated operator for outlier removal specifically designed for this kind of sources.
In \gaia DR3, outlier filtering relied on a series of operators described in the data release documentation.\footnote{\url{https://gea.esac.esa.int/archive/documentation/GDR3/Data_analysis/chap_cu7var/sec_cu7var_global/ssec_cu7var_global_processing.html}} In the present release, the \texttt{RemoveOutliersFaintAndBrightOperator (ROFABO)} was added to increase light curve cleaning, with parameters to be optimised according to the scientific case.
In the SOS-AGN module, this operator in particular eliminated all transits with uncertainty greater than 0.5 mag in \gmag and 1 mag in the \gbp and \grp bands.

\subsection{\texttt{structure\_function\_index}}
\begin{figure}
\centering
\includegraphics[width=\hsize]{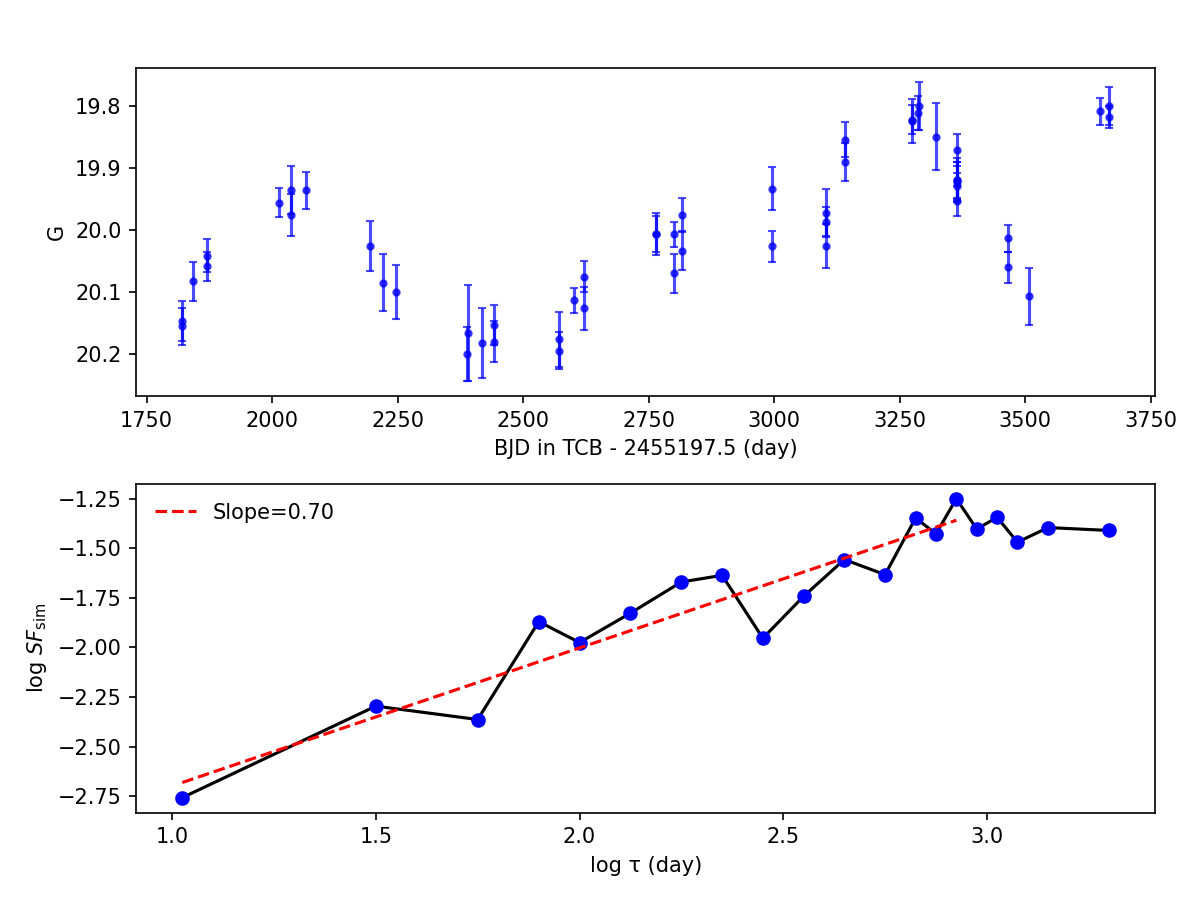}
\caption{Top: \gmag-band light curve of a representative variable AGN (\gaia DR4 385000868503296). Bottom: Structure function ($\rm SF_{sim}$) in log-log space computed using the \gaia DR4 method based on irregular logarithmic binning in time lag $\tau$. The SF slope was derived from a single least-squares linear fit performed in the interval $1 \leq \log(\tau) \leq \log(\tau_{\max})$, where $\tau_{\max}$ corresponds to the maximum of the SF. The binning scheme was defined to ensure a comparable number of data pairs per bin across the full range of time lags.}
\label{fig:slope}
\end{figure}

The second mandatory parameter is the index of the structure function (SF), \texttt{structure\_function\_index}.
The SF is defined as \citep{simonetti1985}
\begin{equation}
\mathrm{SF_{sim}}(\tau) = \left[ \mathrm{mag}(t) - \mathrm{mag}(t+\tau) \right]^2
\label{eq:sf},
\end{equation}
where $\tau$ is the time lag between pairs of observations. 
The index of the SF, i.e. the slope of the SF in the $\log(\mathrm{SF})$ versus $\log(\tau)$ diagram, is a powerful parameter for selecting AGNs, which are known to exhibit long-term variability with typically steep slopes (e.g.\ $> 0.25$).
In that diagram, the SF is expected to show a plateau at short time lags (dominated by noise) that is followed by an approximately linear increase and eventually a second plateau at long time lags. The second transition point marks a characteristic variability timescale.
An example of the \gaia DR4 light curve and corresponding SF is displayed in Fig.~\ref{fig:slope}.

In \gaia DR3, the SF slope was estimated using four different methods (based on linear and logarithmic binning, with and without weighting, and a variogram approach), and the final value was obtained as the average of these estimates. For \gaia DR4, we adopted a simplified and more robust approach based on a single implementation of the SF. The light curves were first cleaned by removing data points with large photometric uncertainties ($\sigma > 0.2$ mag), which are typically associated with outliers and can significantly bias the SF.
The SF was then computed using logarithmic bins in $\tau$. Unlike in Paper I, the bin widths are not constant. The bin edges were defined a priori to ensure an approximately uniform number of pairs contributing to each bin, taking into account the irregular sampling of \gaia light curves. This produced an adequate sampling at both short and long time lags while ensuring sufficient statistics in each bin.
The slope was then estimated by performing a linear regression in the $\log(\mathrm{SF})$ versus $\log(\tau)$ plane within a defined interval.
The lower boundary was fixed to $\log(\tau) = 1$, which was assumed to correspond to the transition from the noise-dominated plateau to the rising part of the SF. 
The upper limit was defined as the value of $\tau$ at which the SF reaches its maximum. The \texttt{vari\_agn} table also reports the uncertainty on the index, \texttt{structure\_function\_index\_scatter}.

\subsection{\texttt{qso\_variability} and \texttt{non\_qso\_variability}}
\label{sec:bb11}
\begin{figure}
\centering
\includegraphics[width=\hsize]{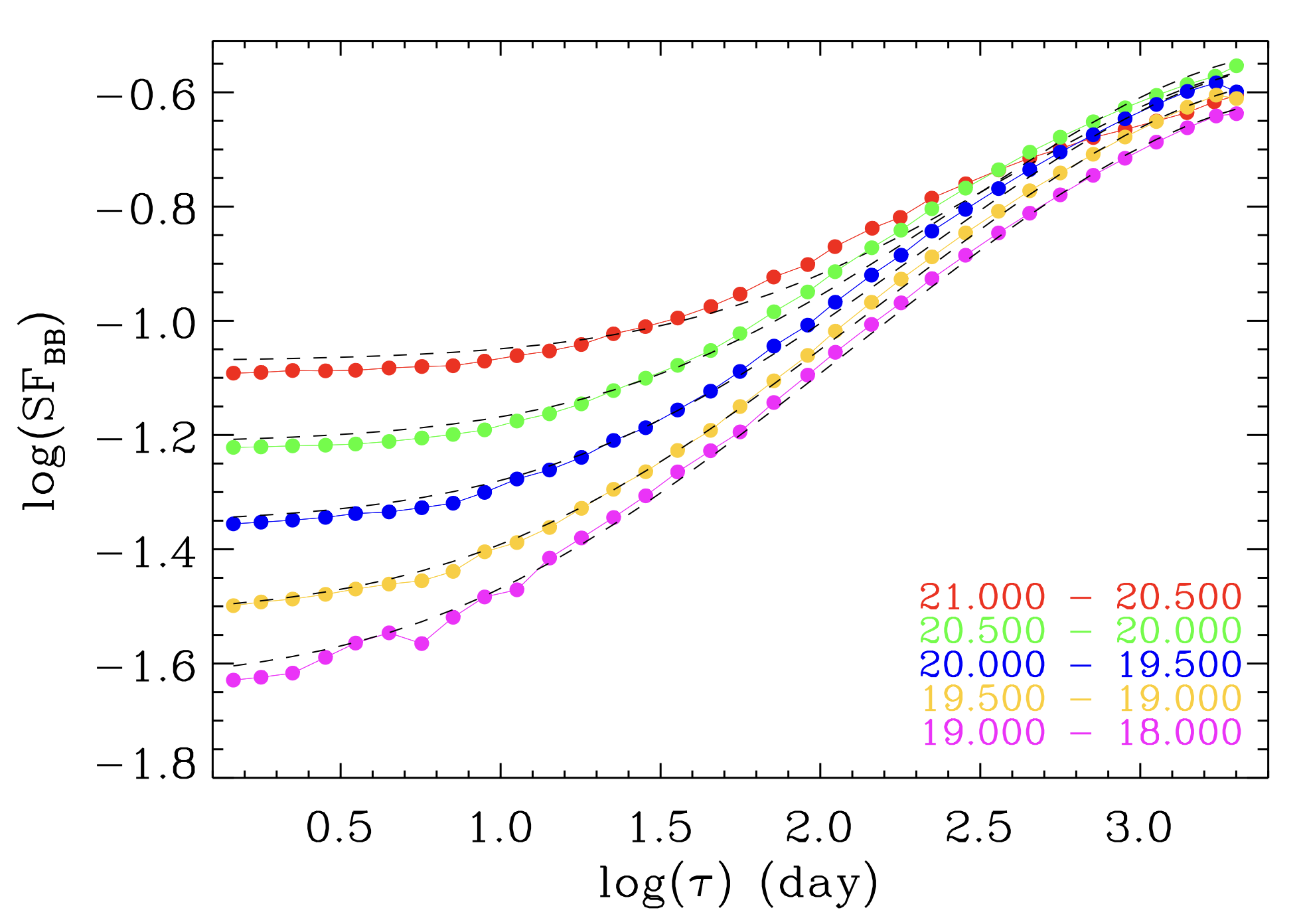}
\caption{Average SFs ($\rm SF_{BB}$) as a function of time lag ($\tau$) obtained by using about 1.5 million AGNs from \gaia-CRF3 observed in at least 20 epochs in DR4. The average SFs were evaluated in different magnitude intervals, which are indicated by different colours in the figure. The corresponding best-fit models, obtained using Eq.~\ref{eq:sfbb}, are shown as dashed lines.}
\label{fig:sf}
\end{figure}

The third and fourth mandatory parameters are the \texttt{qso\_variability} and \texttt{non\_qso\_variability} metrics (provided in the \texttt{vari\_agn} table), originally introduced by \citet{butler2011}. These quantities are based on the characterisation of variability through a damped random walk description of the SF.
Following the procedure of Paper I, we constructed DR4 SFs for the sources included in the \gaia-CRF3 sample.
Taking into account that we considered only objects with at least 20 epochs, this sample contains about 1.5 million sources. 
These were grouped into magnitude bins, and average SFs were calculated for each bin.
The resulting mean SFs are shown in Fig.~\ref{fig:sf} together with their damped random walk model fits described below. 

The original parametrisation derived by \citet{butler2011} from SDSS $g$-band light curves in the Stripe~82 region was adapted to the \gaia data using the following expression:
\begin{equation}
\rm SF_{BB}(\tau) = \eta^2 + \sigma^2 \left[1 - \exp(-\tau/\tau_0)\right],
\label{eq:sfbb}
\end{equation}
where $\eta^2$ accounts for the noise contribution and $\sigma^2$ is the intrinsic variance between observations. In this analysis, we adopted a fixed value of $\tau_0 = 1~000$~days.

\begin{figure}
\centering
\includegraphics[width=9cm]{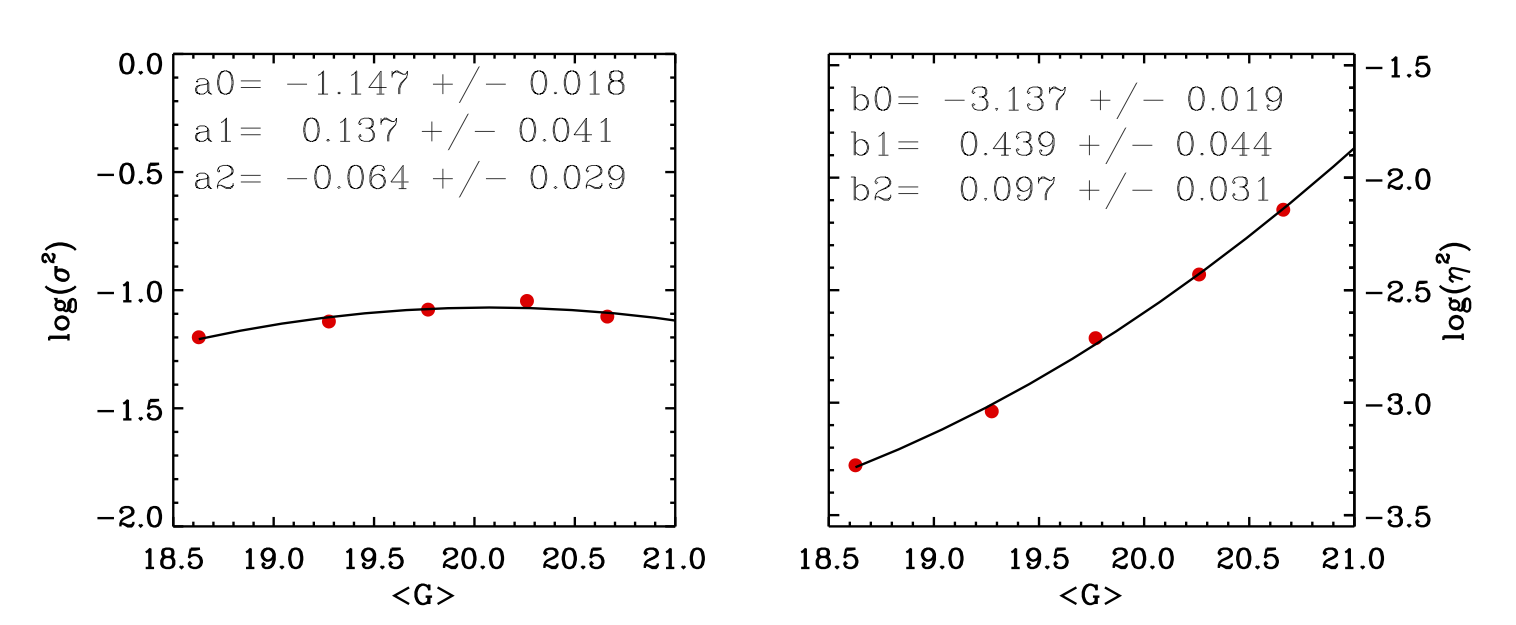}
\caption{Outcome of the quadratic modelling of $\log \sigma^2$ and $\log \eta^2$, which parametrize the $SF_{\rm BB}$ defined in Eq.~\ref{eq:sfbb}. Each point represents a different magnitude bin as defined in Fig.~\ref{fig:sf}. The fitted coefficients $a_i$ and $b_i$, obtained from Eqs.~\ref{eq:sigma} and \ref{eq:noise}, are reported in the figure legends.}
\label{fig:bb}
\end{figure}

The model was fitted to the mean SFs in each magnitude bin to determine the parameters $\eta^2$ and $\sigma^2$. 
Their dependences on the average magnitude $\langle G \rangle$ of the bin (see Fig.~\ref{fig:bb}) were fitted by quadratic relations of the form
\begin{equation}
\log \sigma^2 = a_0 + a_1 (\langle G \rangle - 19) + a_2 (\langle G \rangle - 19)^2,
\label{eq:sigma}
\end{equation}
\begin{equation}
\log \eta^2 = b_0 + b_1 (\langle G \rangle - 19) + b_2 (\langle G \rangle - 19)^2,
\label{eq:noise}
\end{equation}
from which the coefficients $a_i$ and $b_i$ were obtained. 
The parameters $\eta$ and $\sigma$ were used to estimate the expected amplitude of the intrinsic variability and the level of photometric noise. Together with the individual observation times, they define a temporal covariance matrix that describes the expected variability according to the QSO model. The inverse covariance matrix was then used to determine the weighted mean magnitude and the chi-square statistic of the observed light curve with respect to the QSO variability model. The \texttt{qso\_variability} and  \texttt{non\_qso\_variability} metrics\footnote{These quantities correspond to the logarithm of the original metrics defined by \citet{butler2011}.} were subsequently derived from the chi-square statistic, the observed photometric variance, and the trace of the inverse covariance matrix.

\subsection{\texttt{vari\_agn\_membership\_score}}
The \texttt{vari\_agn\_membership\_score} is defined within the SOS-AGN module and is published exclusively in the \texttt{qso\_candidates} table. It is based on the Mahalanobis distance in a four-dimensional feature space describing variability properties in the \gaia time series, including the \citet{butler2011} parameters (\texttt{qso\_variability} and \texttt{non\_qso\_variability}), the \texttt{structure\_function\_index}, the \texttt{fractional\_variability\_g}, and the \href{https://gea.esac.esa.int/archive/documentation/GDR4/Gaia_archive/chap_datamodel/sec_dm_variability/ssec_dm_vari_summary.html#vari_summary-abbe_mag_g_fov}{\texttt{abbe\_mag\_g\_fov}} statistic.

The {\texttt{abbe\_mag\_g\_fov}} statistic is defined as
\begin{equation}
\texttt{abbe\_mag\_g\_fov}={{\sum_{i=1}^{N-1} (G_{i+1}-G_i)^2} 
\over {2 \sum_{i=1}^{N}(G_i-\bar{G})}},
\end{equation} 
where $\bar{G}$ is average magnitude of the time series, corresponding to \texttt{mean\_mag\_g\_fov} in the \texttt{vari\_summary} table.

The Mahalanobis distance is defined as
\begin{equation}
D^2 = (\mathbf{x}-\mathbf{m})^T C^{-1} (\mathbf{x}-\mathbf{m}),
\end{equation}
where $\mathbf{x}$ is the vector of the observed variability features for a given source, while $\mathbf{m}$ and $C$ are the mean vector and covariance matrix computed from reference samples (discussed below).
The Mahalanobis distance is then inverted and rescaled through a Gaussian function mapping the result to the interval [0,1]:
\begin{equation}
\texttt{vari\_agn\_membership\_score} = \exp\!\left[-D^2 / (2\,\rho^2)\right].
\label{maha}
\end{equation}

As in Paper I, the parameter $\rho$ was set to 2.7 to have more than 90\% of \gaia-CRF3 sources with a score greater than 0.5.
To avoid penalising the most extremely variable blazars, which constitute a numerically small but highly interesting class of AGNs with peculiar variability properties, the final \texttt{vari\_agn\_membership\_score} was computed as the maximum of two independent values, derived with respect to two distinct reference samples: AGNs and blazars. For the AGN reference set, we used the \gaia-CRF3 sample \citep{klioner2022}, whereas the blazar reference sample is based on sources from the BZCAT5 catalogue \citep{massaro2015}, selecting objects with $G$-band variability amplitude \texttt{range\_mag\_g\_fov} greater than 1.8. 

\begin{figure}
\centering
\includegraphics[width=9cm]{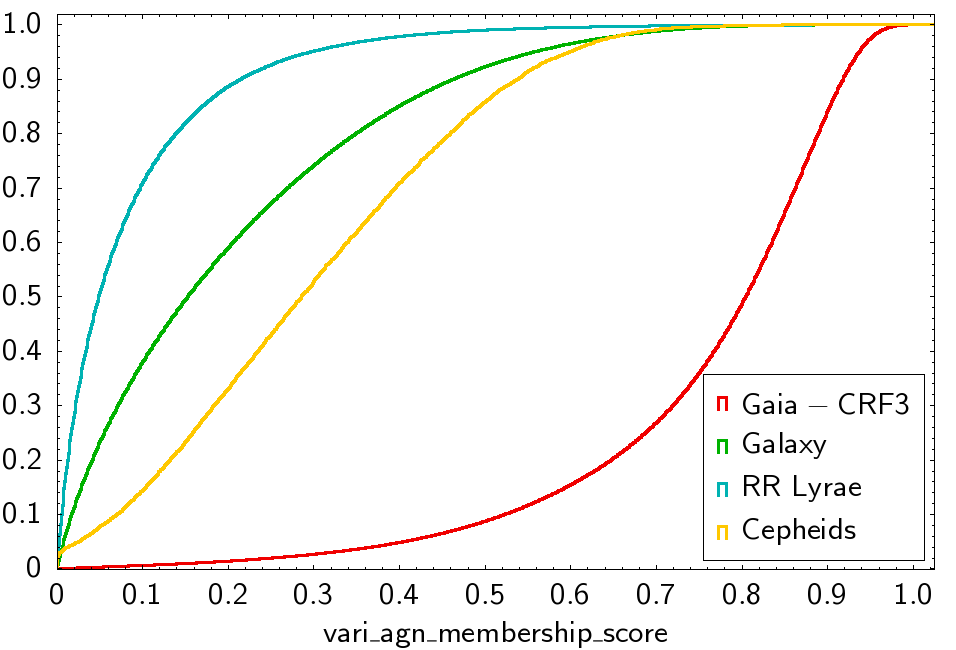}
\caption{Forward cumulative distribution of the \texttt{vari\_agn\_membership\_score} for AGN candidates from the \gaia-CRF3 sample together with comparison samples drawn from \gaia DR3 catalogues, including approximately one million galaxies, about 178\,000 RR Lyrae, and $~11~500$ Cepheid stars. The AGN population shows systematically higher scores with respect to the other source classes, with more than 90\% of \gaia-CRF3 AGN candidates exhibiting values above 0.5.}
\label{fig:membership}
\end{figure}

For validation purposes, the resulting score distribution was compared against that of approximately one million galaxies \citep{rimoldini2023} as well as those of RR Lyrae and Cepheid stars in the corresponding DR3 catalogs \citep{clementini2023,ripepi2023}. The resulting comparison, shown in Fig.~\ref{fig:membership}, confirms that the AGN candidates occupy a distinct region of the score distribution with respect to these other classes of variable sources.

A novelty with respect to \gaia DR3 is the calculation of 20 variability features for each source, which are described in Appendix A. They are meant to help characterise sources and can be used for machine learning classification of variable sources.

\section{Selection procedure}
\label{sec:sele}
The initial sample includes the 8\,684\,226 sources selected by the general supervised classification module, which provides input sources for most of the specific object studies, such as the AGN module. For an overview of the \gaia~DR4 variability pipeline, see Fig.~15.1 of \citet{audard2026b}.
For the next filtering steps, we used a preliminary version of \gaia-CRF4 as a guiding sample, which contains 1\,888\,148 bona fide AGNs.\footnote{The final version of the \gaia-CRF4 includes 2\,827\,696 AGNs.} These were extracted from catalogues including sources that were selected using multi-wavelength data (from the radio band to the $\gamma$-ray energies) and different selection criteria and whose astrometric properties met those expected for AGNs. Further details on the \gaia-CRF4 sample can be found in \citep[][]{klioner2026}.
To simplify, in the paper we refer to this sample as \gaia-CRF4. After complying with the SOS-AGN rules (at least 20 epochs and membership score defined), the number of variable AGN candidates and \gaia-CRF4 sources decreased to 5\,815\,129 and 1\,777\,517, respectively.
In the following, we describe the filtering criteria adopted to obtain a robust purity-driven sample of  variable AGNs. 
The procedure is similar to that followed in Paper I, with some differences. In particular, we no longer applied a cut based on colour indices since we saw that its effect was negligible in terms of eliminated sources while risking the removal of interesting objects, such as images of lensed quasars \citep{raiteri2026}.

\subsection{Probability}
The first step involved a cut on the probability for a source to be an AGN according to the classification module.
We required the following cut,
$\rm probability > 0.98$,
which reduced the number of AGN candidates to 2\,417\,934 and that of \gaia-CRF4 sources to 1\,771\,468.

\subsection{Structure function index}
\begin{figure}
\centering
\includegraphics[width=\hsize]{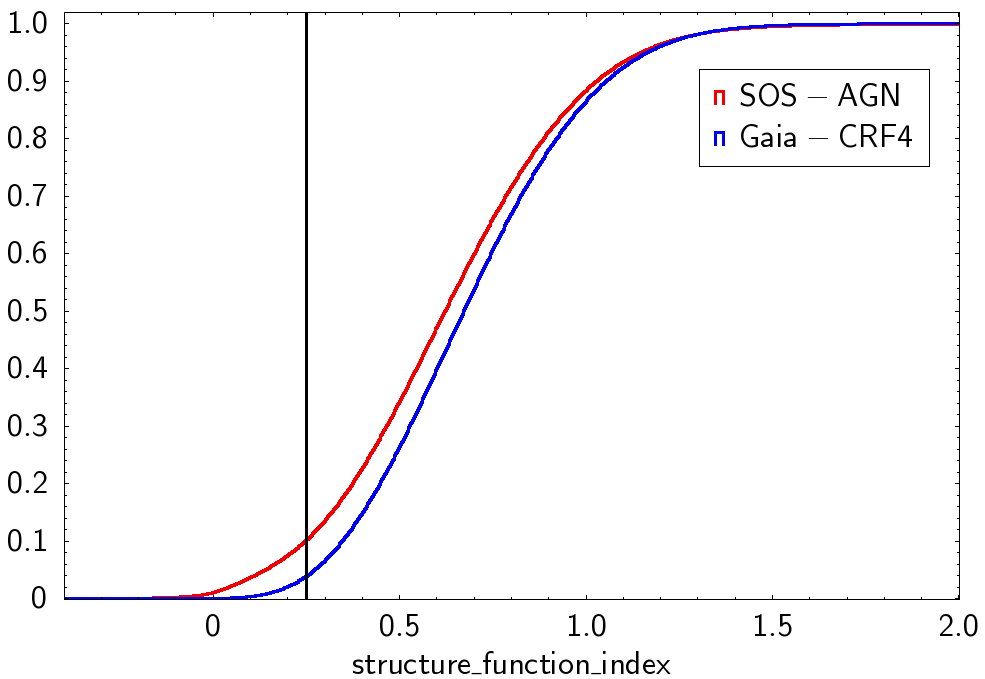}
\caption{Normalised forward cumulative distribution of the structure\_function\_index for the $\sim 2.4$ million variable AGN candidates (red) compared with the \gaia-CRF4 sources (blue). The vertical line marks the selection threshold of 0.25, corresponding to the minimum index value required for a source to satisfy the selection criterion.}
\label{cut_slope}
\end{figure}

Figure~\ref{cut_slope} shows the normalised forward cumulative distribution of the index of the $SF_{\rm sim}$ defined as in Eq.~\ref{eq:sf} for the $\sim 2.4$ million variable AGN candidates present in the sample compared with the \gaia-CRF4 sources.
As in Paper I, we required $\texttt{structure\_function\_index} > 0.25$, which implies losing $\simeq 5\%$ of the reference sample.
After this step, the SOS-AGN sample contained 2~170~103 sources and the \gaia-CRF4 sample had 1~700~978 objects.

\subsection{Butler and Bloom metrics}
\begin{figure}
\centering
\includegraphics[width=\hsize]{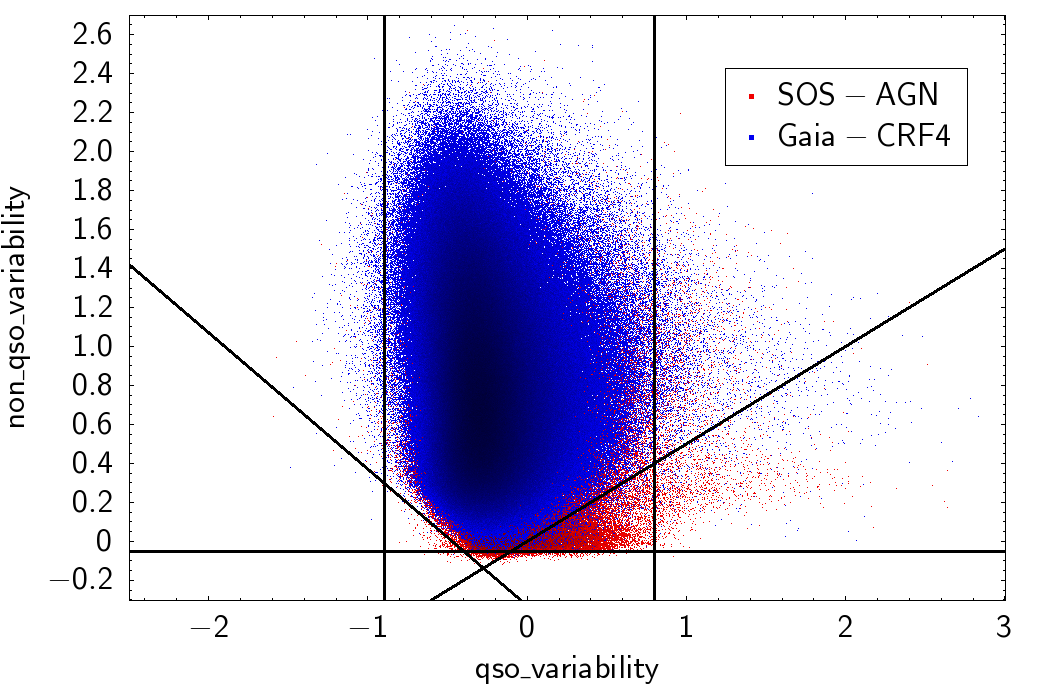}
\caption{\texttt{non\_qso\_variability} versus \texttt{qso\_variability} diagram showing the distribution of the variable AGN candidates (red) against those belonging to the \gaia-CRF4 sample (in blue). The lines mark the selection cuts adopted to identify the AGN candidates and reject contaminating sources.}
\label{cut_bb}
\end{figure}

In the $\texttt{non\_qso\_variability}$ versus $\texttt{qso\_variability}$  diagram (see Fig.~\ref{cut_bb}), we selected sources in the region defined by the following conditions:

$\texttt{qso\_variability} > -0.9$,

$\texttt{qso\_variability} < 0.8$,

$\texttt{non\_qso\_variability} > -0.05$,

$\texttt{non\_qso\_variability} > -0.7 \times \texttt{qso\_variability} - 0.33 $, and

$\texttt{non\_qso\_variability} > 0.5 \times \texttt{qso\_variability}$.

After this filtering, we were left with  2\,141\,344 sources in SOS-AGN and 
1\,694\,993 in \gaia-CRF4.

\subsection{Abbe and RUWE}
\begin{figure}
\centering
\includegraphics[width=\hsize]{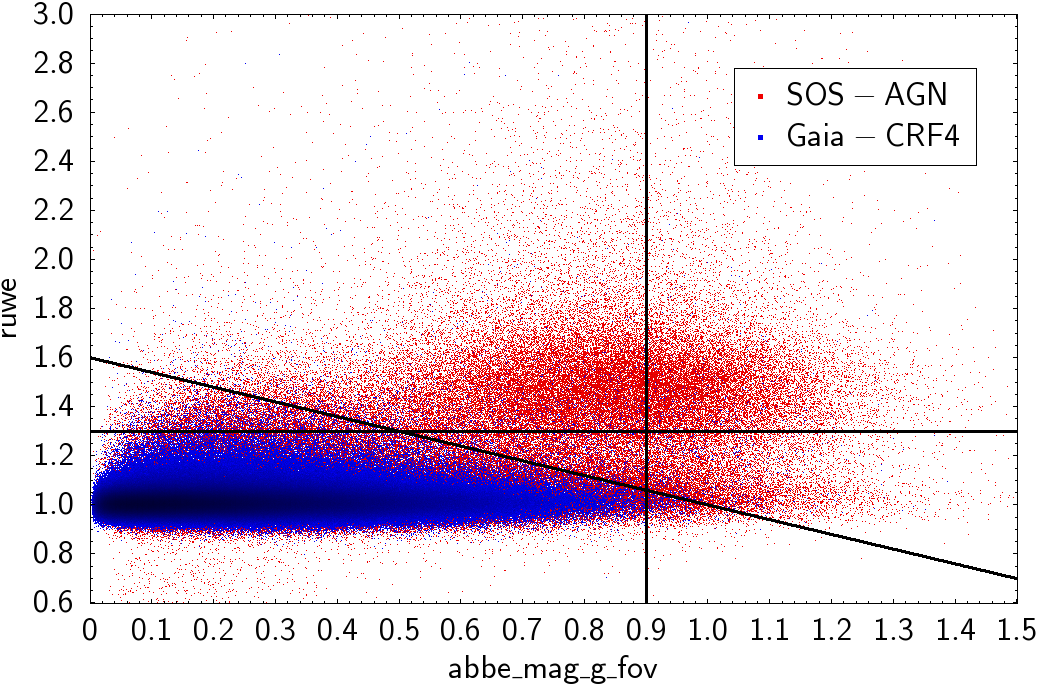}
\caption{Comparison of the \texttt{ruwe} versus \texttt{abbe\_mag\_g\_fov} metrics for the variable AGN candidates (red) and for the \gaia-CRF4 sources (blue).}
\label{cut_abbe}
\end{figure}

Two other useful parameters to select AGNs are the Abbe and renormalised unit weight error (RUWE) metrics. The former is an indicator of variability, with small values corresponding to smooth behaviour, as in the case of AGN variability. The latter refers to the astrometric characterisation, with values around one indicating agreement with a single-star model.
We kept objects in the RUWE versus Abbe region within the boundaries (see Fig.~\ref{cut_abbe})

$\texttt{abbe\_mag\_g\_fov} < 0.9$,

$\texttt{ruwe} < 1.3$, and

$\texttt{ruwe} < -0.6 \times \texttt{abbe\_mag\_g\_fov} + 1.6 $.

The cut in RUWE also removed many normal galaxies, which may show some variability as a consequence of the \gaia scanning law \citep{holl2023}.
After this filtering, the SOS-AGN sample contained 2\,079\,893 sources and the \gaia-CRF4 sample still had 1\,689\,800 objects.

\subsection{Environment}
To avoid selection in very crowded sky regions such as the Galactic plane and Magellanic Clouds, where source confusion prevents reliable identification of AGNs, we set a limit for the number density of sources within 100 arcsec from the sources.
We maintained sources with $\texttt{numdensity100asec} < 0.007 \, \rm arcsec^{-2}$, and thus 1\,973\,028 sources in SOS-AGN and 1\,649\,332 in \gaia-CRF4 remained.

\subsection{Scan angle}
\gaia scanning law can produce spurious variability that can be checked by analysing the correlation between the photometry and either the corrected excess flux or image parameter determination (IPD) model \citep{holl2023}. These correlations are quantified, respectively, by the parameters \texttt{phot\_g\_corr\_exf} and \texttt{phot\_g\_corr\_ipd}, which are published in the table \texttt{spurious\_signal}.

\begin{figure}
\centering
\includegraphics[width=\hsize]{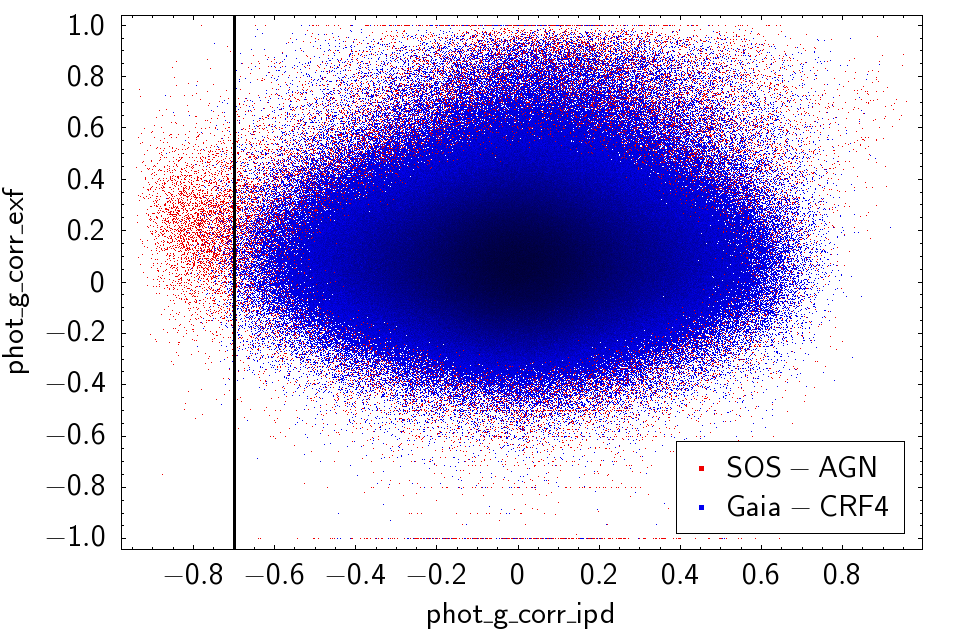}
\caption{Distribution of the AGN candidates in the \texttt{phot\_g\_corr\_exf} versus \texttt{phot\_g\_corr\_ipd} plane. The vertical line marks the threshold \texttt{phot\_g\_corr\_ipd}=$-$0.7, below which sources are excluded to remove objects affected by spurious variability related to the Gaia scanning law.}
\label{cut_scan}
\end{figure}

In Fig.~\ref{cut_scan} we plot our candidates in the \texttt{phot\_g\_corr\_exf} versus \texttt{phot\_g\_corr\_ipd} diagram, which shows that most of the \gaia-CRF4 sources have $\texttt{phot\_g\_corr\_ipd} > -0.7$, which was then used as a filter.
After this cut, the number of sources left in SOS-AGN was 1\,969\,110, while those in \gaia-CRF4 numbered 1\,648\,882.

\subsection{Astrometric parameters}

Due to being sources at cosmic distances, AGNs can be selected by requiring that they have a negligible parallax and proper motion. Taking into account the uncertainties, we applied the following astrometric filters:
\begin{equation*}
|(\texttt{parallax}+0.046)/\texttt{parallax\textunderscore error}| < 5,
\end{equation*}

\noindent
where the value 0.046 represents the global zero point for parallaxes in \gaia-DR4 \citep{klioner2026}.

The requirement for the proper motion is that the quantity
\begin{equation}
      \texttt{pm\_chi} = \sqrt{\frac{\alpha^2 + \beta^2 - 2 \, \alpha \, \beta \, \gamma}{1- \gamma^2}} <5,
      \label{eq:pm}
\end{equation}
where $\alpha$ and $\beta$ are the normalised proper-motion components in right ascension and declination, respectively, and $\gamma$ is their correlation coefficient. These quantities are defined as $\alpha = \texttt{pmra}/\texttt{pmra\_error}$, $\beta = \texttt{pmdec}/\texttt{pmdec\_error}$, and $\gamma = \texttt{pmra\_pmdec\_corr}$, where \texttt{pmra}, \texttt{pmdec},
\texttt{pmra\_error}, \texttt{pmdec\_error}, and  \texttt{pmra\_pmdec\_corr} are given in the \texttt{gaia\_source} table.

\begin{figure}
\centering
\includegraphics[width=\hsize]{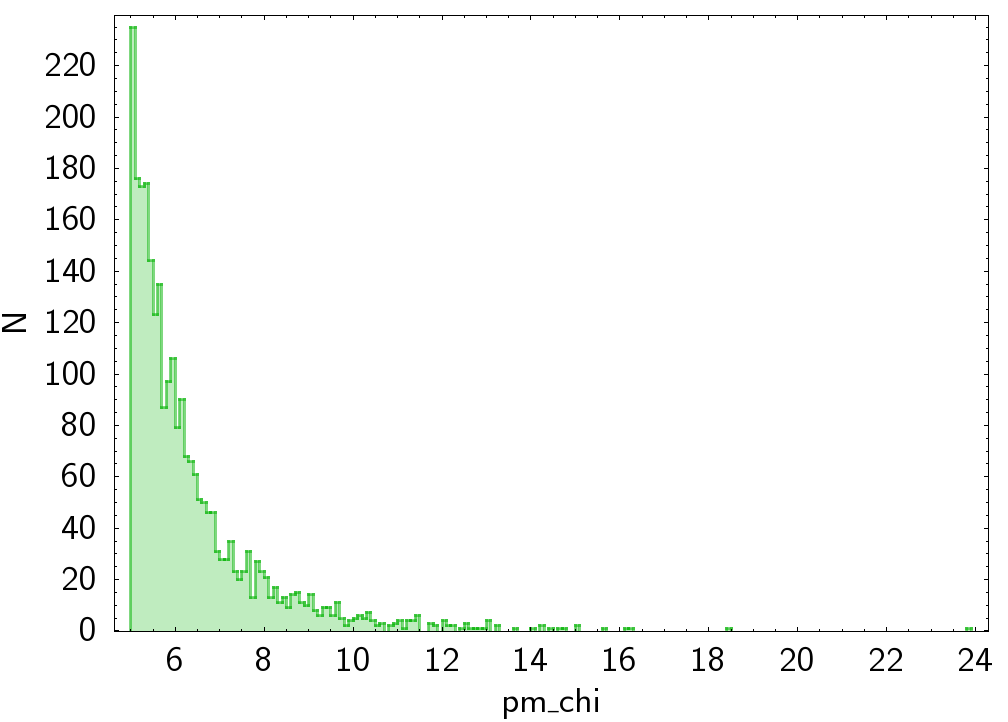}
\caption{Distribution of the proper motions of the 2~594 sources excluded from the sample after applying the proper-motion cut defined by Eq. \ref{eq:pm}.}
\label{pm_eliminate}
\end{figure}

The cut in $\texttt{pm\_chi}$ eliminated 2~594 sources, whose distribution of proper motions is shown in Fig.~\ref{pm_eliminate}. Among them, there may be some genuine AGNs, as the existence of AGNs with high proper motion due to intrinsic phenomena has been claimed by some authors \citep{blinov2021,souchay2022}. A deeper analysis of these sources is underway.

At the end of the astrometric selection, the SOS-AGN sample contained 1\,966\,437 sources, 1\,648\,882 of which are in the \gaia-CRF4 sample. We further eliminated 66 objects in the SOS-AGN sample, five of which are also in \gaia-CRF4, because they were recognized to be contaminants after a comparison with \gaia DR4 catalogues of other variable sources \citep{eyer2026}.
Therefore, the final number of selected variable AGN candidates is 1\,966\,371, which are tabulated in the \texttt{vari\_agn} table. Similar to Paper I, we name this sample 
`GLEAN2' (Gaia variabLE AgN 2), while `CANOE2' (CANdidates tO Explore 2) is used for the 317\,494 sources in GLEAN2 that are not included in \gaia-CRF4. 
Fig.~\ref{fig:flow_chart} summarises the series of filters applied in the selection procedure, specifying the number of AGNs surviving the various steps in the GLEAN2 and \gaia-CRF4 samples.

A cross-match between GLEAN and GLEAN2 resulted in 845\,942 sources in common. Most of the GLEAN objects that are not in GLEAN2 were lost because of insufficient sampling.

\section{Completeness}
\label{sec:copu}

The completeness of the GLEAN2 sample can be evaluated with respect to samples of confirmed AGNs, keeping in mind that the aim of the catalogue is not to provide a complete AGN census but rather a sample of AGNs showing detectable variability in the \gaia data.
We evaluated the expected fraction of variable AGNs by looking at the number of \gaia-CRF4 sources that have a probability greater than 50\% of being variable according to the GVD module.
The \gaia-CRF4 catalogue contains 1~888~146 sources, and the GVD analysis indicates that 1\,850\,383 of them are expected to be variable. This means that about 98\% of the \gaia-CRF4 sources are classified as variable, providing a direct estimate of the fraction of AGNs expected to be recovered by a variability-based selection among all the sources included in AGN catalogues.

\subsection{Comparison with the SDSS}
We first compared GLEAN2 with the SDSS DR16Q v4 catalogue \citep{lyke2020}.
To allow for a direct comparison with the analysis performed in Paper I, we selected the same sky region,
$+10 \deg < \rm dec < +50 \deg$ and $130 \deg < \rm ra <220 \deg$.
This region contains 224\,752 SDSS DR16Q sources, of which 160\,464 have a counterpart in \gaia DR4 (obtained through a cross-match with the table \texttt{gaia\_source} using a 1.5 arcsec radius). Thus, about 29\% of the SDSS DR16 sources have not been detected by \gaia.
On the other side, by considering the sources detected and using the 0.98 variability fraction derived from GVD, we estimated that 157\,255 of these sources are likely variable AGNs that we should recover in our sample.
The GLEAN2 catalogue contains 207\,328 sources in this area, with 118\,281 objects having an SDSS DR16Q counterpart.
Therefore, there are $\sim 32\%$ more variable AGNs in GLEAN2 than what we expected to find.
However, referring to the common sources, the fraction of expected variable SDSS AGN recovered by GLEAN2 is
$118~281/157~255=0.75$,
corresponding to a completeness of about 75\% with respect to the SDSS DR16Q sample. This percentage can be normalised by the factor 32/29, i.e.~by the ratio between the percentage of GLEAN2 sources exceeding the expectations and that of the sources in SDSS DR16Q not included in \gaia DR4 and thus not in GLEAN2, to obtain the overall completeness of GLEAN2 in that region, which is about 83\%.
Amongst the 207\,328 GLEAN2 sources in this sky region, 89\,047 are not present in the SDSS DR16Q catalogue, and of these, 12\,176 are in the CANOE2 sample, including 1\,378 new AGN candidates not found in any other external catalogue (see below).

\subsection{Comparison with other AGN catalogues}
To evaluate the effectiveness of the filtering procedure, we cross-matched the initial sample of variable sources identified by the GVD module with a number of AGN catalogues containing more than 10000 objects. The results are presented in Table~\ref{tab:cross}.
For each catalogue, including \gaia-CRF4, we list the total number of sources ($N_{\rm cat}$), 
the number of matches between the catalogue sources and the variable objects in the initial classification sample that constitutes the input to the SOS-AGN module ($N_{\rm match,ini}$), 
the number of sources retained in the final GLEAN2 catalogue ($N_{\rm match,GLEAN2}$), 
the corresponding filtering survival fraction ($N_{\rm match,GLEAN2}/N_{\rm match,ini}$), 
the number of associated CANOE2 sources ($N_{\rm match,CANOE2}$), and the catalogue reference. 
The filtering survival fraction quantifies the efficiency of the selection procedure and can be interpreted as the probability that a variable AGN candidate survives all the filtering steps. This is another 
way of estimating the completeness with respect to the considered catalogues.

\begin{table*}
    \caption{Results of the cross-match of the GLEAN2 and CANOE2 samples with large AGN catalogues in the literature.}\centering
\begin{tabular}{lrrrrrc} 
\hline\hline 
    Catalogue  & $N_{\rm cat}$& $N_{\rm match,ini}$ & $N_{\rm match,GLEAN2}$ & Ratio & $N_{\rm match,CANOE2}$ & Reference\\
     \hline
    WISE  C75    & 20\,907\,127 & 1\,562\,312 & 1\,231\,863 & 0.79 & 75\,066 &1\\
    QZO & 4\,849\,574 & 1\,453\,372 & 1\,135\,205 & 0.78 & 110\,545 &2\\
    WISE R90    &4\,543\,530 & 1\,204\,866 & 1\,001\,506 & 0.83 & 39\,953 &1\\
    \gaia--unWISE    & 2\,734\,464 & 2\,232\,644 & 1\,757\,112 & 0.79 & 153\,107 &3\\
    \gaia-DR2  & 2\,690\,021& 1\,247\,827 &1\,023\,207 & 0.82  & 39\,165 &4\\
     LQAC6    &2\,073\,099 & 1\,666\,937 & 1\,431\,341 & 0.86  &17\,971 &5\\
    \gaia-CRF4  & 1\,888\,146 &  1\,852\,425 & 1\,648\,877 & 0.89 &  0 &  6\\
    DESI DR1 (QSO) & 1\,772\,694 & 737\,990 & 457\,516 & 0.62 &42\,608 &7\\
     SDSS DR16Q Superset v3    & 1\,440\,615 & 483\,896 & 382\,934 & 0.79 &16\,827 &8\\
    AllWISE AGN    & 1\,354\,775 & 645\,719 &555\,431 & 0.86 & 14\,689 &9\\
    Quaia    & 1\,295\,502 & 1\,284\,993 & 1\,216\,940 & 0.95 & 13\,815 &10\\
    MILLIQUAS  & 1\,021\,800& 610\,958 & 491\,943& 0.81 &22\,136 &11\\
    eROSITA$^a$ & 930\,532 & 471\,423 & 367\,205 & 0.78 & 39\,878 &12\\
   SDSS DR16Q v4    & 750\,414 & 472\,280 & 380\,858 & 0.81 &16\,451 &8\\
   SDSS DR20Q & 243\,257 & 216\,812 & 187\,147 & 0.86 &9\,454 &13\\
    LQRF    & 100\,165 & 96\,913 & 90\,685 & 0.94 & 863 &14\\
    BROS      & 88\,211 & 8\,619 &5\,948 & 0.69 & 450 &15\\
    APOP (QSO) & 86\,821 & 84\,238  & 79\,732 & 0.95 & 612 &16\\
    LAMOST5    & 52\,453& 43\,702 & 42\,607 & 0.97 & 135 &17\\
    2QZ  & 49\,425& 28\,298 &25\,007 & 0.88 & 735 &18 \\
    OCARS    &13\,589 & 7\,807 & 5\,222 & 0.67 & 180 &19\\
    Seyfert  & 11\,101 & 9\,881 & 8\,196 & 0.83  & 227 &20\\
    \hline
    \end{tabular}\\
    \footnotesize{Note: $^a$ eRASS:3 AGN sample extracted following the prescription in \cite{ramos2026};
    (1) \cite{assef2018}; (2) \cite{nakoneczny2025}; (3) \cite{shu2019}; (4) \cite{bailer2019}; (5) \cite{souchay2024}; (6) \cite{klioner2026}; (7) \cite{juneau2026}; (8) \cite{lyke2020}; (9) \cite{secrest2015}; (10) \cite{storey2024};   (11) \cite{flesch2023}; (12) \cite{ramos2026}; (13) \cite{sdss2026}; 
    (14) \cite{andrei2009}; (15) \cite{itoh2020}; (16) \cite{qi2015}; (17)\cite{yao2019}; (18) \cite{croom2004}; 
    (19) \cite{malkin2018}; (20) \cite{rakshit2017}}\\
    \label{tab:cross}
\end{table*}

By looking at the filter survival fractions obtained for the external AGN catalogues (Table~\ref{tab:cross}), we observed that, overall, the performance of the selection procedure is significantly improved with respect to the GLEAN catalogue published in Paper I. Out of the 22 catalogues considered here, only three show survival fractions between 60\% and 70\%, while in all the remaining cases they exceed 70\%, with several reaching values above 90\%. The average survival fraction is $\sim 83\%$, compared to about 65\% found for GLEAN in Paper I. This improvement reflects both improved \gaia variability processing and the availability of much longer photometric time series in DR4, which allows for a substantially larger fraction of genuine variable AGNs to pass the selection criteria.

\subsection{Completeness as a function of brightness}

\begin{figure}
   \centering
   \includegraphics[width=8cm]{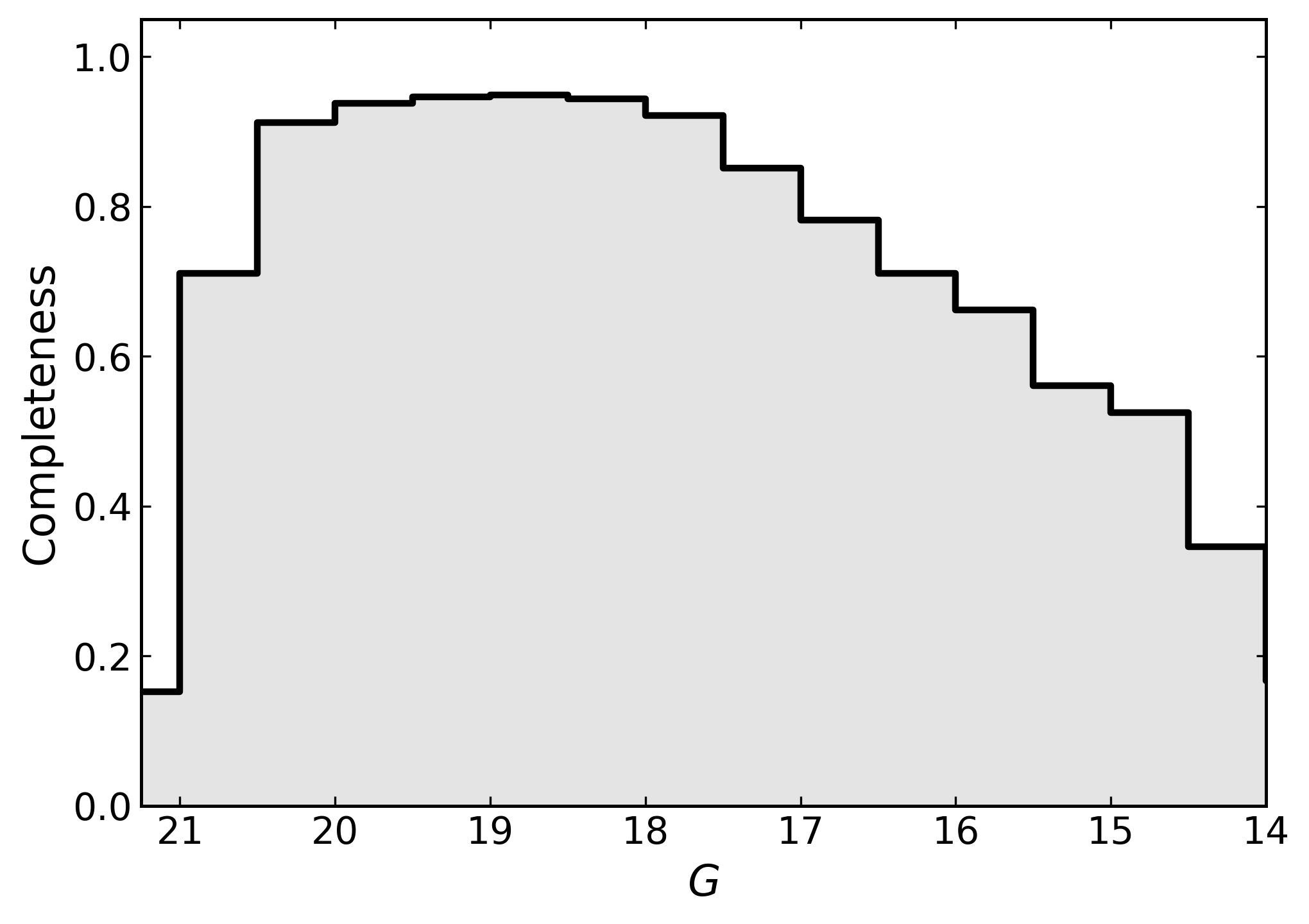}
   \caption{Completeness of the GLEAN2 sample estimated with respect to the \gaia-CRF4 sample as a function of \gmag.}
   \label{fig:cvg}
\end{figure}

Table~\ref{tab:cross} includes the estimate of completeness with respect to \gaia-CRF4, which is 89\%.
We used this reference sample to explore the completeness as a function of \gmag, calculated as the fraction of variable \gaia-CRF4 sources recovered by GLEAN2 in magnitude bins. Figure~\ref{fig:cvg} shows that the completeness is only 0.15 for the faintest objects with $\gmag>21$. It abruptly increases to $\sim 0.71$ for sources with \gmag=20.5--21 and then remains above 0.90 in the magnitude range 17.5--20.5, reaching a maximum of $\sim 0.95$ for \gmag=18.5--19. The completeness gradually decreases for $\gmag < 17.5$ and drops to 0.35 at \gmag=14--14.5. The loss of the brightest sources in the \gaia-CRF4, which in any case represent a small fraction of the whole sample, is mainly due to the filter using the \citet{butler2011} metrics (see Sect.~\ref{sec:bb11}). This indicates a peculiar variability behaviour departing from that of the bulk of quasars, as shown, for example, by blazars.

The behaviour of completeness versus \gmag in Fig.~\ref{fig:cvg} differs from that found for the GLEAN sample in \gaia DR3 (see Fig.~24 of Paper I), where the completeness strongly increased from about 0.2 at \gmag=20.5--21 to $\sim 1$ at $\gmag < 16$.
The disagreement between the completeness distributions in DR3 and DR4 is mainly related to the different construction strategy adopted for the two catalogues.
In GLEAN, some bright AGNs known to be variable but that did not survive the selection procedure were manually included in the final catalogue.
The reason for doing so was to also provide the light curves for these sources by including them in our catalogue since the complete Gaia light-curve information was not published for all sources in DR3.
This was no longer necessary for GLEAN2 because the full photometric time series are published in DR4. Therefore, no sources were artificially added to the final sample after application of the selection criteria.
The completeness shown in Fig.~\ref{fig:cvg} therefore represents the direct outcome of our selection process without any additional correction for specific classes of sources.
More specifically, the number of candidates brighter than \gmag=17 in GLEAN was 3463 (0.40\%), while it is 2967 (0.15\%) in GLEAN2.

\section{Purity}
The purity of the GLEAN2 sample is defined as the fraction of genuine variable AGNs among all selected sources.
A conservative lower limit can be obtained from the ratio between the number of \gaia-CRF4 sources included in the sample and the total number of GLEAN2 objects. Since 1\,648\,877 of the 1\,966\,371 GLEAN2 sources belong to the \gaia-CRF4 catalogue, this lower limit is about 84\%.

The cross-match with external AGN catalogues, i.e.~the catalogues listed in table~\ref{tab:cross} plus the blazar catalogues BZCAT5 \citep{massaro2015}, provides additional support for the reliability of the sample. Of the 317\,494 CANOE2 sources, 245\,808 are independently identified in at least one external AGN catalogue, while the remaining 71\,686 objects 
constitute the New Candidates sample used in the following sections (4\,810 of which were already recognised as new candidates in Paper I).
If we consider multiple selections of the same object with different methods as an indication of a genuine AGN nature, we can claim that only about 4\% of our GLEAN2 sample may include contaminants, raising the purity to $\sim 96\%$.

\section{Sample properties}

\subsection{Distribution in magnitude}
\begin{figure}
   \centering
   \includegraphics[width=8cm]{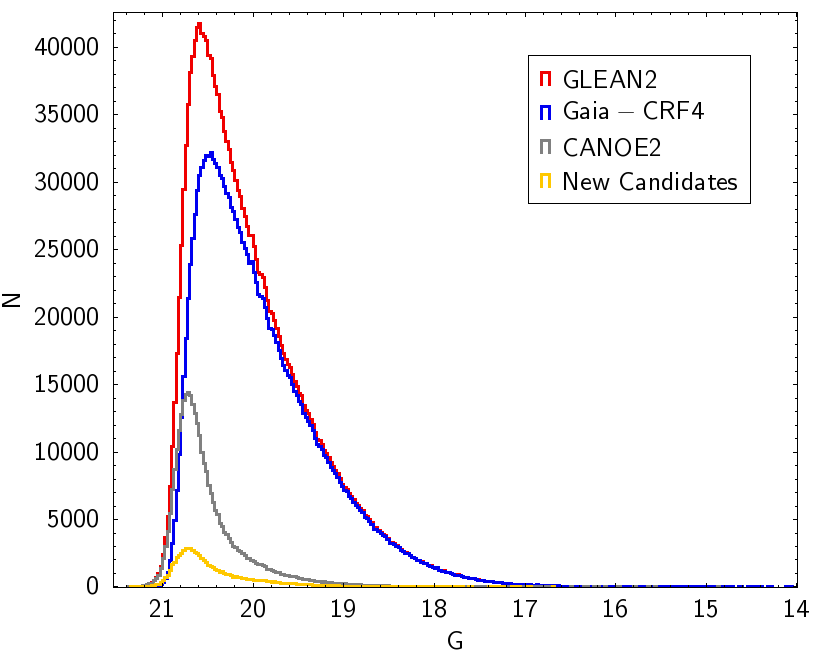}
   \caption{Distributions in magnitude of the GLEAN2, \gaia-CRF4, CANOE2, and New Candidates samples.}
   \label{fig:gmag}
\end{figure}

Fig. \ref{fig:gmag} shows the distributions in magnitude of the various samples discussed in this paper.
The \gaia-CRF4 distribution peaks at \gmag=20.5, while those of GLEAN2, CANOE2, and New Candidates samples peak at \gmag=20.6, 20.7, 20.7, respectively. About 89\% of the CANOE2 sources and 85\% of the new candidates are fainter than \gmag=20. Therefore these two samples represent a population of very faint AGNs.  

\subsection{\gaia colours}
\begin{figure}
   \centering
   \includegraphics[width=\hsize]{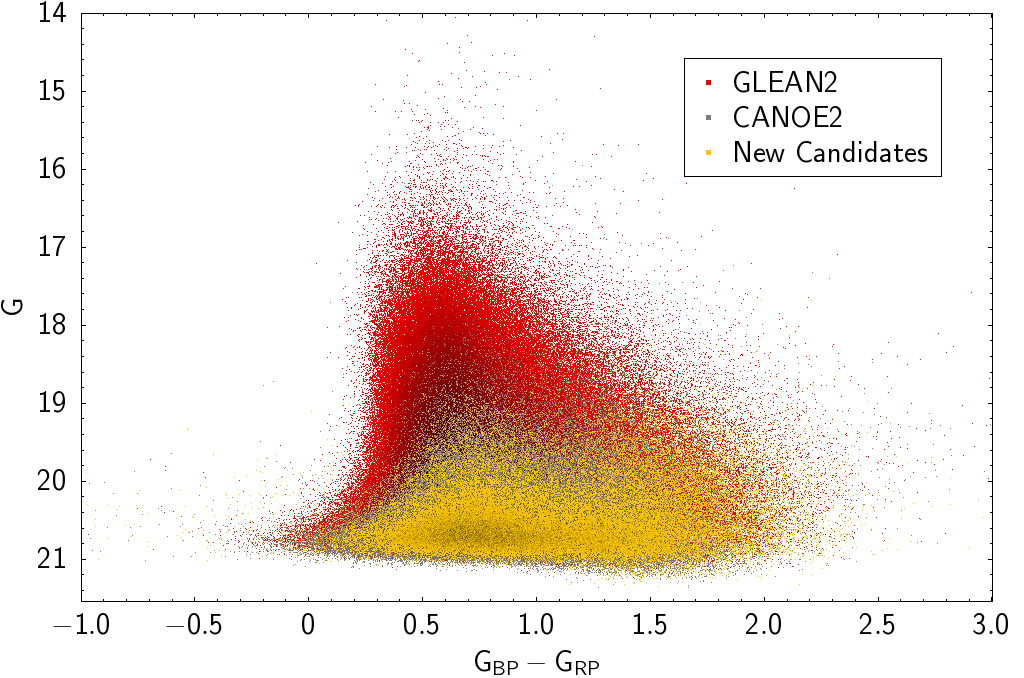}
      \caption{\gaia colour--magnitude diagram (\gmag versus $G_{\rm BP}-G_{\rm RP}$) for the GLEAN2, CANOE2, and New Candidates samples.}
         \label{fig:gcol}
   \end{figure}

Fig.~\ref{fig:gcol}  presents the \gaia colour--magnitude diagram for the GLEAN2, the CANOE2, and the New Candidates samples. 
It was built with the median values in the time series (\texttt{median\_mag\_bp}, \texttt{median\_mag\_g\_fov}, and \texttt{median\_mag\_rp}) available in the \texttt{vari\_summary}. 
The CANOE2 sources are contained within the region traced by the GLEAN2 objects.
The new candidates span essentially the same $G_{\rm BP}-G_{\rm RP}$ colour range as the GLEAN2 and CANOE2 samples, indicating photometric properties consistent with those of previously known AGNs. However, they are predominantly concentrated among the faintest end, close to the survey limiting magnitude ($G\simeq20.5$--21). This suggests that many of these objects may have escaped inclusion in previous AGN compilations primarily because of their faintness. 

\begin{figure}
\centering
\includegraphics[width=\hsize]{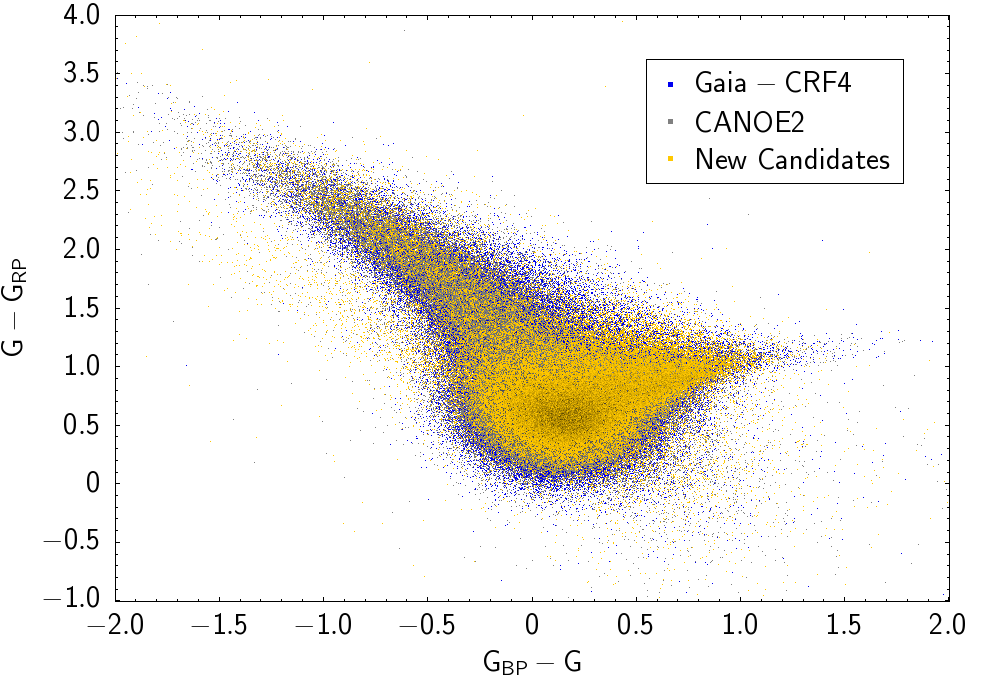}
\caption{\gaia colour--colour diagram (\gmag-\grp versus \gbp-\gmag) for the \gaia-CRF4, CANOE2, and New Candidates samples.}
\label{color}
\end{figure}

Fig.~\ref{color} shows the variable AGN samples in the \gaia colour-colour plot, using again the median values in the time series. The figure highlights that most of the sources in the CANOE2 and the New Candidates samples lie well within the region covered by the \gaia-CRF4 sources, confirming the reliability of our selection.

\subsection{Distribution in the sky}
\begin{figure}
   \centering
   \includegraphics[width=8cm]{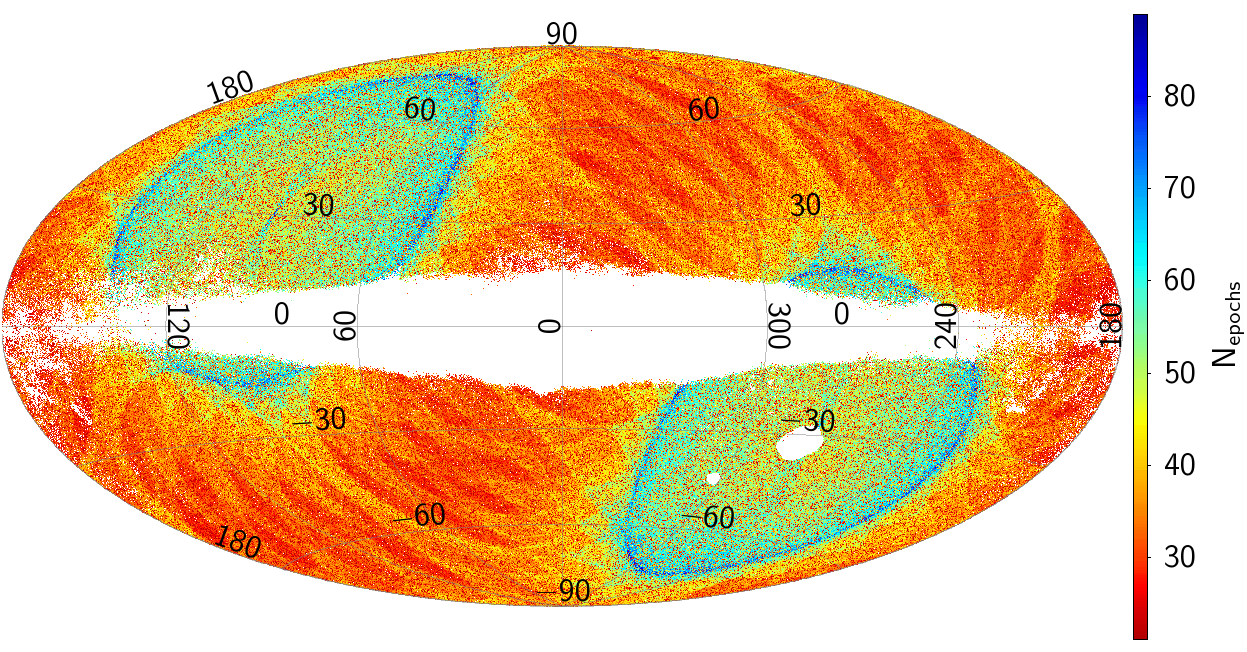}
    \includegraphics[width=8cm]{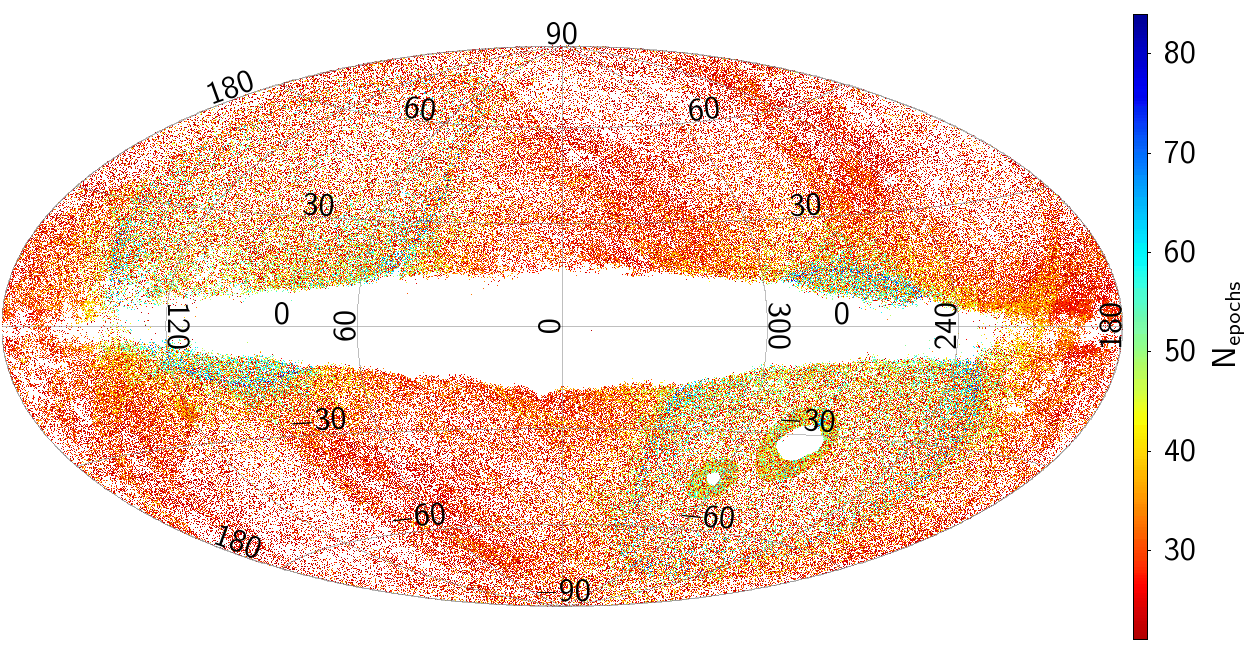}
    \includegraphics[width=8cm]{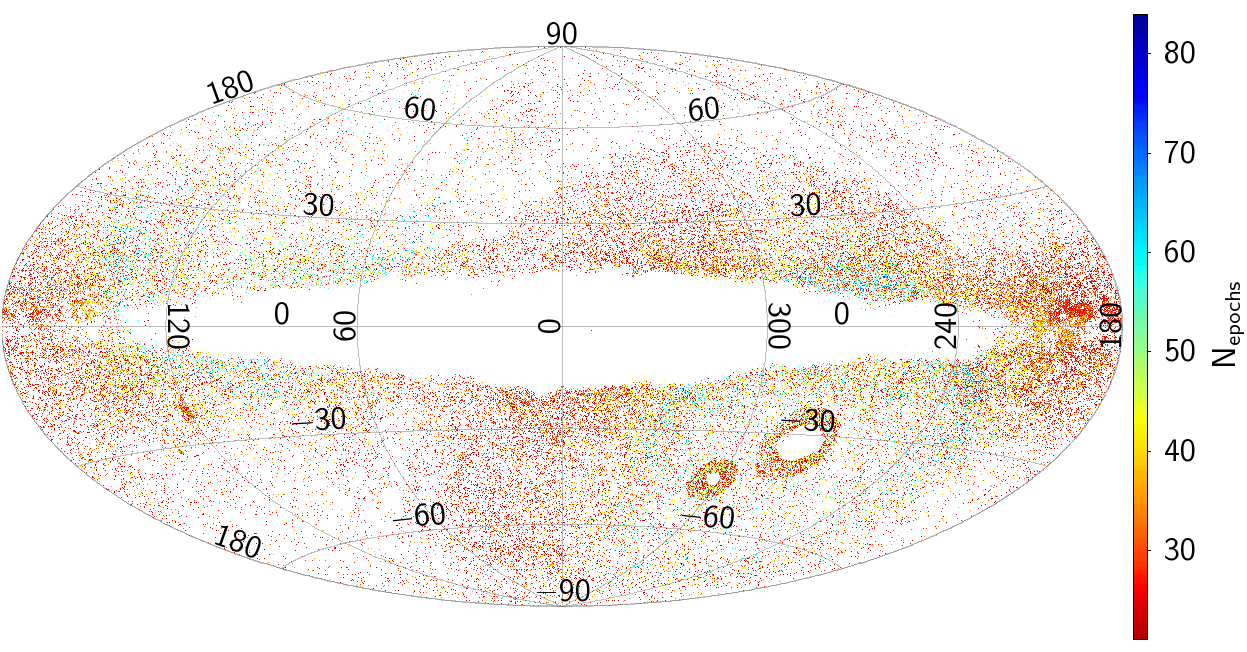}
    \caption{Distributions in the sky (in Galactic aitoff coordinates) of the sources in the GLEAN2 (top), CANOE2 (middle), and New Candidates (bottom) samples colour-coded according to the number of observing epochs. 
              }
         \label{fig:skymap}
   \end{figure}

The distributions in the sky of the sources in the GLEAN2, CANOE2, and New Candidates samples are displayed in Fig. \ref{fig:skymap}. They are colour-coded according to the number of observing epochs. 
The effect of \gaia scanning law on the temporal sampling is evident.
In general, the new candidate sources were observed less frequently.

The Galactic plane is essentially empty, except for some minor contamination. The central part of the Magellanic Clouds is empty too, but with a dense annulus of new candidates around it. This may indicate some degree of contamination by stars but also that we are selecting AGNs in regions of the sky where the presence of AGNs has largely been unexplored.

\subsection{Astrometric properties}
\begin{figure}
   \centering
   \includegraphics[width=8cm]{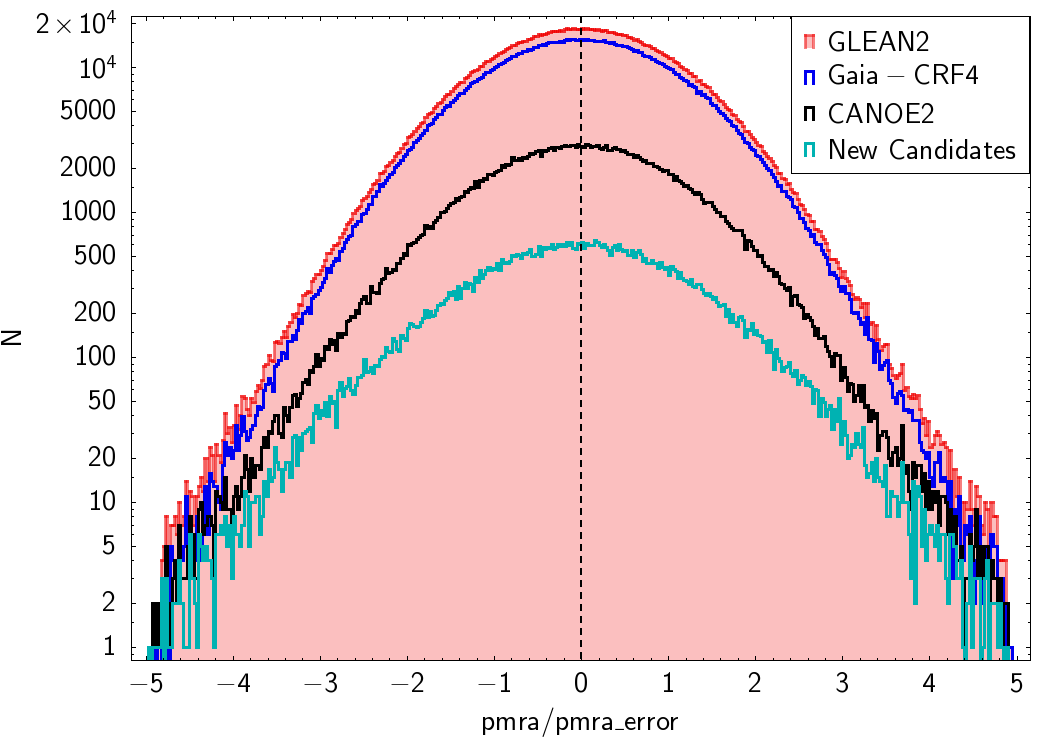}
    \includegraphics[width=8cm]{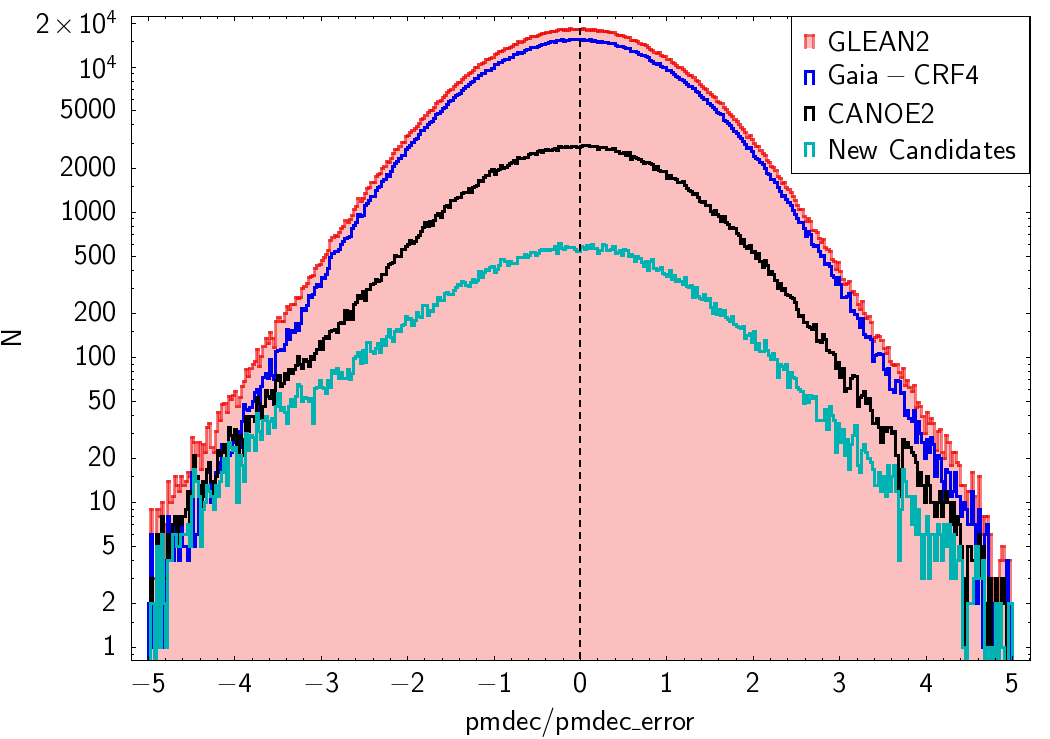}
    \includegraphics[width=8cm]{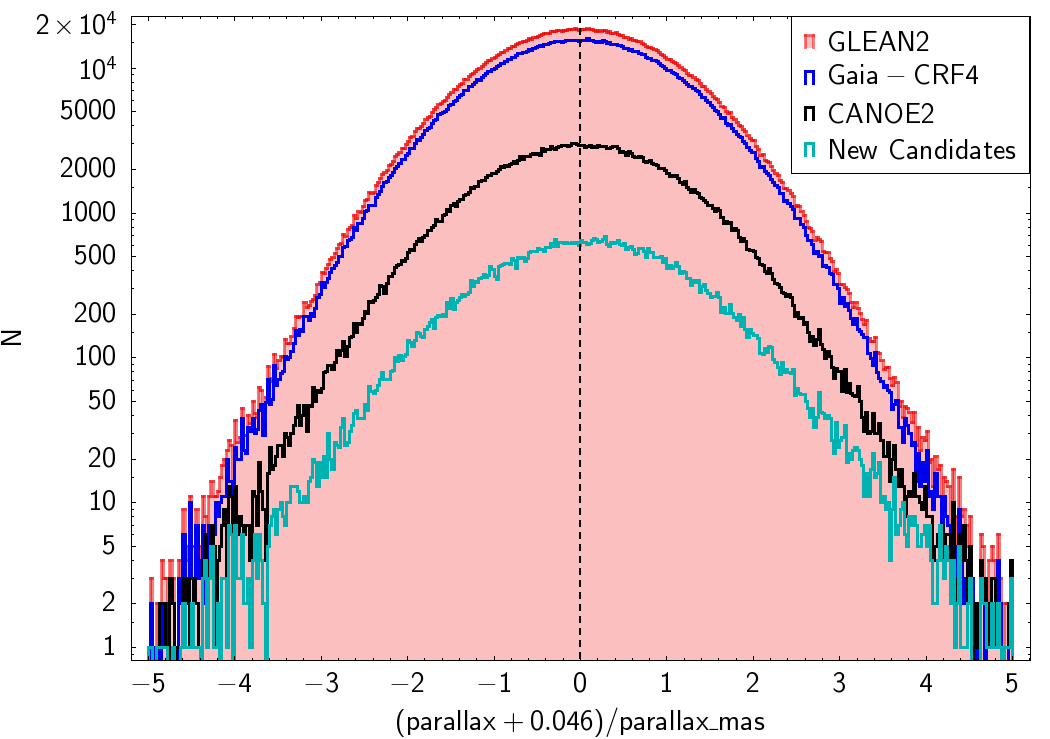}
    \caption{Distributions of proper motion in right ascension (top), proper motion in declination (middle), and parallax (bottom) for the variable AGN samples discussed in the paper. 
              }
         \label{fig:astro}
   \end{figure}

Active galactic nuclei are expected to have small values of parallax and proper motion, and this has sometimes been used to select them. The distribution of these parameters for the GLEAN2, \gaia-CRF4, CANOE2, and New Candidates samples are shown in Fig.~\ref{fig:astro}.
The distributions for our variable AGN samples follow the same behaviour of the \gaia-CRF4 sources, with no appreciable deviations in the tails, which strengthens their belonging to the AGN class \citep{klioner2026}.
This is particularly true for the new candidate sources, providing further support for their AGN nature.

\subsection{Spectroscopic behaviour}

\gaia DR4 provides mean and epoch low-resolution spectra.
As AGNs are mostly faint sources, the quality of these spectra prevented us from performing a detailed spectroscopic analysis.
However, in the case of bright objects, interesting spectroscopic information can be derived.

\begin{figure}
\centering
\includegraphics[width=\hsize]{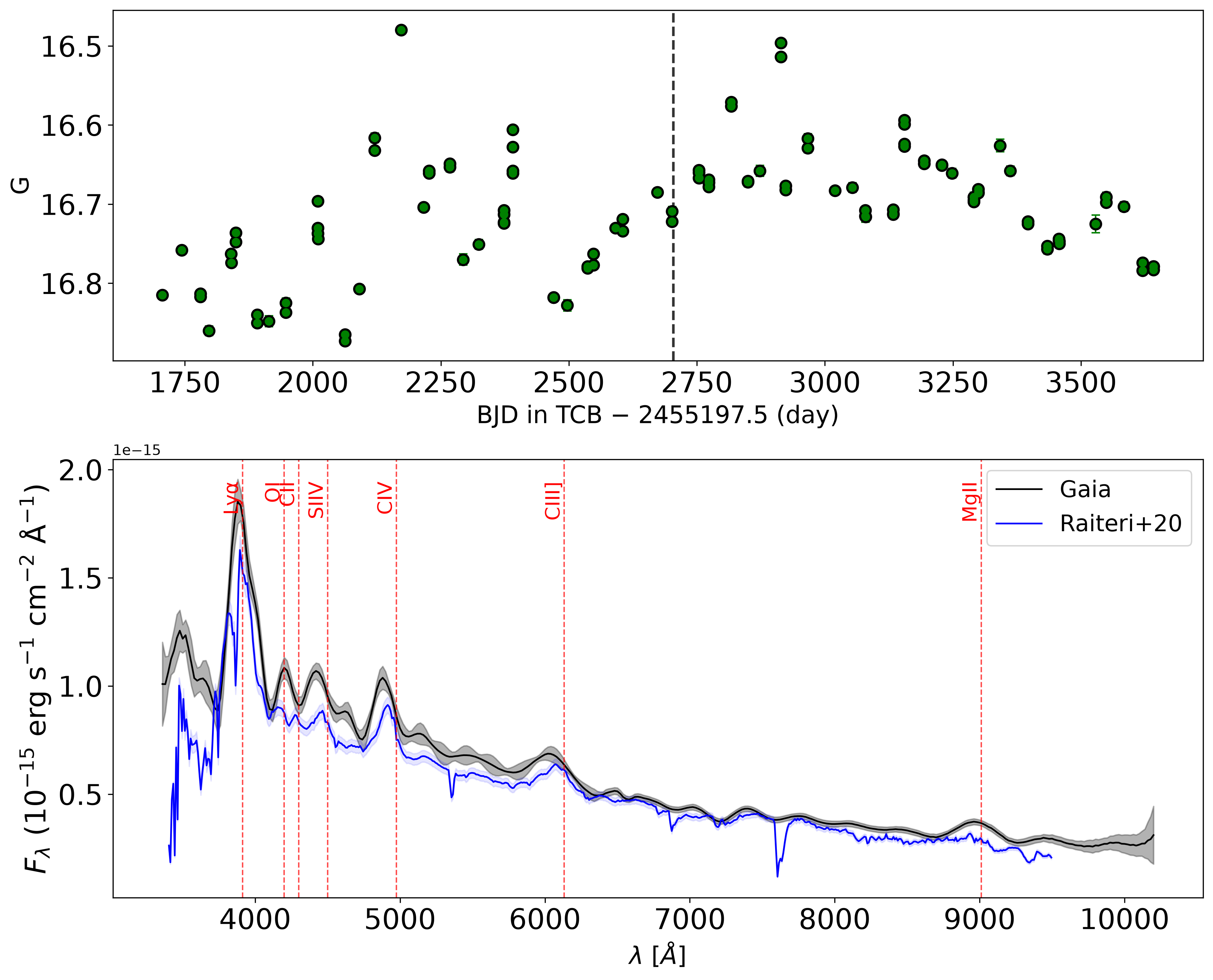}
\caption{Top: \gmag-band light curve of the blazar 4C 71.07. The dashed grey line marks the end of the period covered by \gaia DR3. Bottom: Comparison between its \gaia DR4 spectrum with the mean spectrum published by \citet{raiteri2020}. Vertical red lines identify the AGN broad emission lines at the source redshift. Despite the much lower resolution, the \gaia spectrum clearly identifies the main broad emission lines as well as the line blueshift due to a strong outflow.}
\label{fig:0836}
\end{figure}

Fig. \ref{fig:0836} shows the DR4 \gaia light curve and low-resolution spectrum, as computed by the GaiaXPy tool,\footnote{\url{https://gaia-dpci.github.io/GaiaXPy-website/}} of a well-known very variable blazar, 4C 71.07 (at redshift $z=2.2130$). The spectroscopic properties of this blazar were deeply analysed by \citet{raiteri2020}. In particular, these authors were able to estimate the blueshift of the high-excitation broad emission lines caused by a strong nuclear outflow, which is characterised by increasing velocity moving away from the central supermassive black hole.
Although the \gaia spectrum does not have enough resolution to allow for a detailed analysis, it clearly shows all the main broad emission lines and their blueshift due to the outflow.
   
\begin{figure}
\centering
\includegraphics[width=\hsize]{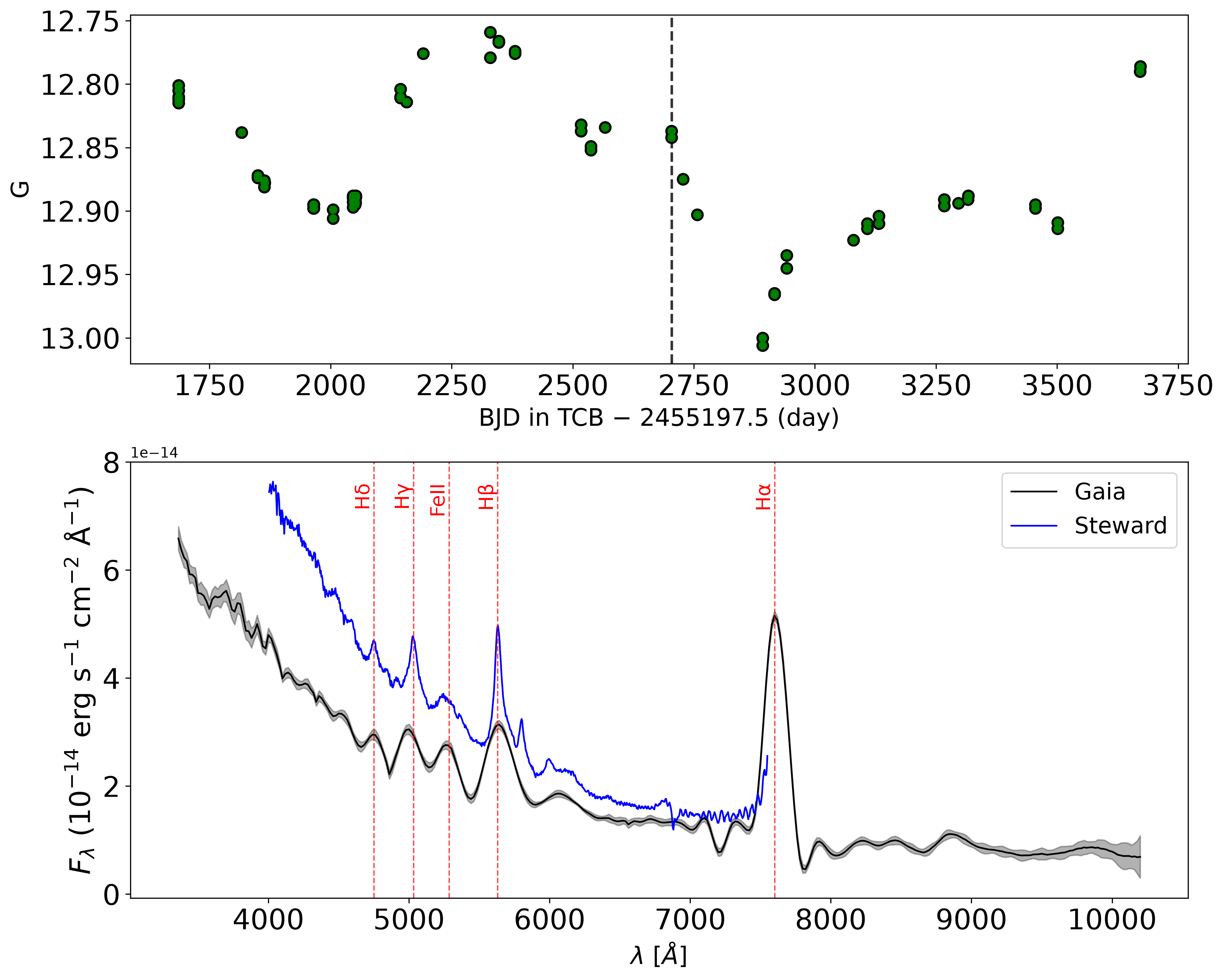}
\caption{Top: \gmag-band light curve of the blazar 3C 273. The dashed grey line marks the end of the period covered by \gaia DR3. Bottom: Comparison between its \gaia DR4 spectrum with that obtained at the Steward Observatory. The \gaia spectrum clearly identifies the first four hydrogen Balmer lines as well as \ion{Fe}{II}.}
\label{fig:3c273}
\end{figure}

Another interesting object is the very bright low-redshift blazar 3C 273 at $z=0.158339$, whose \gaia DR4 light curve and spectrum are shown in Fig. \ref{fig:3c273}. In the \gaia spectrum, one can clearly distinguish the first four hydrogen Balmer lines, \ion{H}{$\alpha$}, \ion{H}{$\beta$}, \ion{H}{$\gamma$}, and \ion{H}{$\delta$}, as well as \ion{Fe}{II}. 
In the figure, the \gaia spectrum is compared with that obtained by observations at the Steward Observatory in the framework of the Ground-based Observational Support of the Fermi Gamma-ray Space Telescope at the University of Arizona.\footnote{\url{https://james.as.arizona.edu/~psmith/Fermi/}}

\section{Broadband multi-wavelength characterisation}

\subsection{Near-infrared properties}
\begin{figure}
\centering
\includegraphics[width=\hsize]{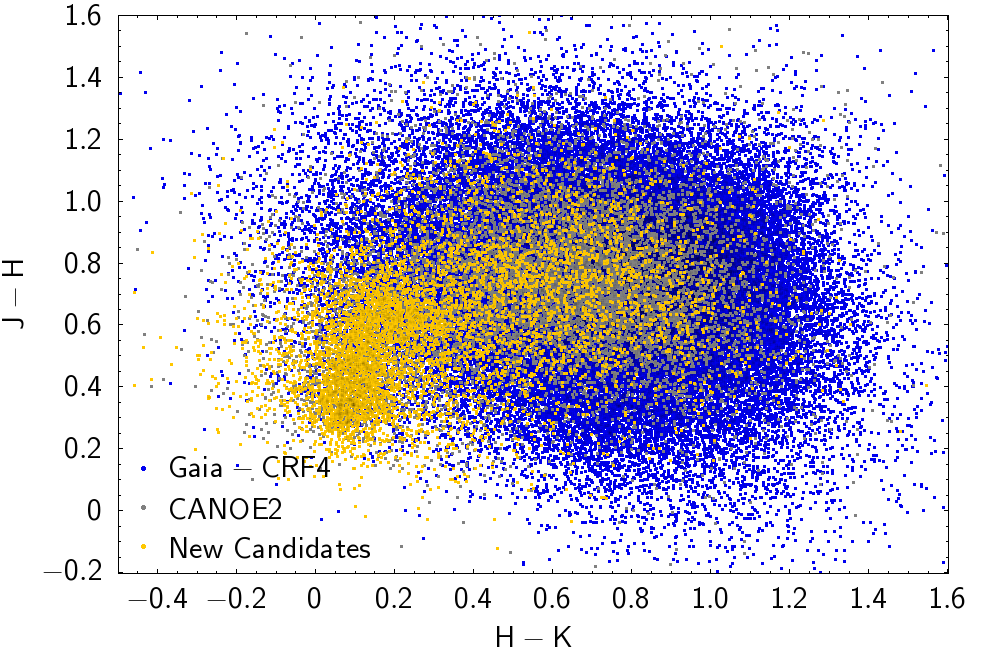}
\caption{Colour--colour diagram of the 84~947 GLEAN2 sources with a near-infrared counterpart in the 2MASS catalogue. Sources belonging to the \gaia-CRF4 sample are shown in blue, while CANOE2 sources are shown in grey, and the new candidates identified in this work are highlighted in a mustard colour.}
\label{color_2mass}
\end{figure}

\begin{figure}
\centering
\includegraphics[width=\hsize]{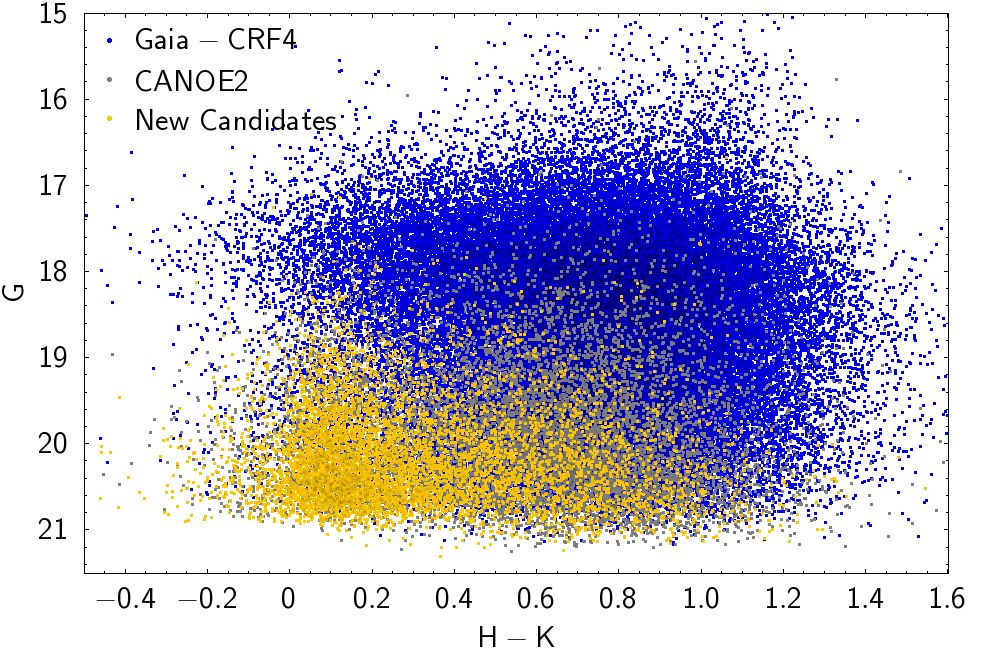}
\caption{Distribution of the same sources as in Fig. \ref{color_2mass} in the \gaia \gmag magnitude versus $H-K$ colour-index plane.}
\label{color_2mass_g}
\end{figure}

Although limited in depth, the Two Micron All Sky Survey
\citep[2MASS;][]{skrutskie2006} can provide some interesting information on the sample properties in the near-infrared spectral range.
The cross-match of the GLEAN2 sample with the 2MASS catalogue with a 3 arcsec radius identified 84\,947 near-infrared counterparts with $S/N > 10$. 
Fig.~\ref{color_2mass} and Fig.~\ref{color_2mass_g} show the 2MASS colour-colour and colour-magnitude diagrams, respectively.
In general, our procedure selected objects with near-infrared properties that overlap with those of the \gaia-CRF4 sources. However, Figs. \ref{color_2mass} and \ref{color_2mass_g} highlight a blob of faint objects with low values of the $H-K$ colour index, i.e.~with `bluer' spectral energy distributions. A similar blob was already present in Paper I, which was somewhat isolated from the rest of the sample. Here, in contrast, there are no clear breaks.

\subsection{Infrared properties}

\begin{figure}
\centering
\includegraphics[width=\hsize]{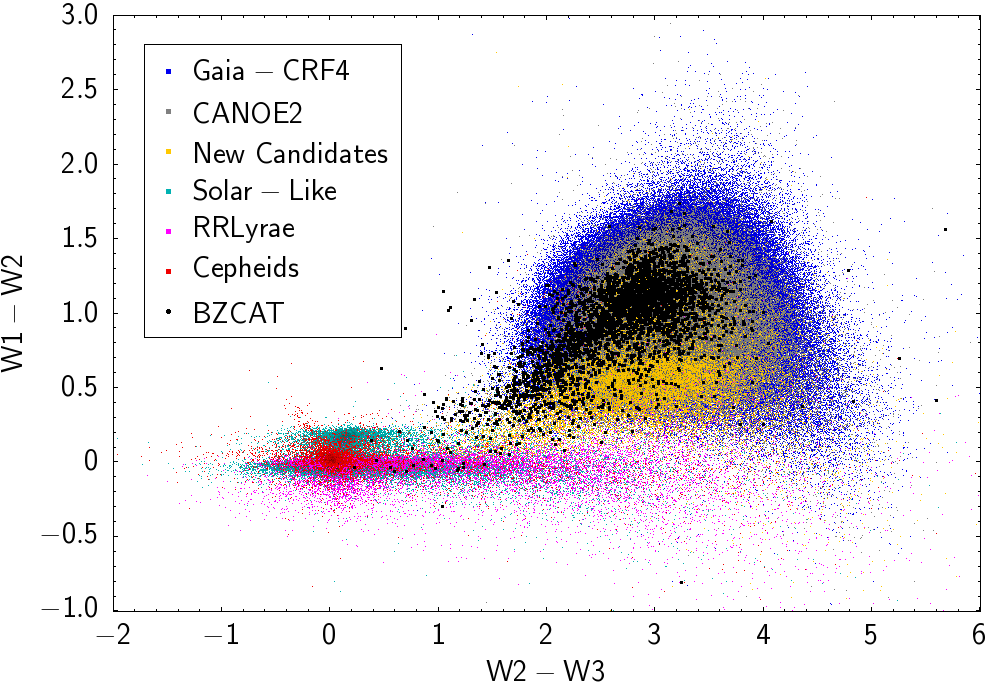}
\caption{\wise colour-colour diagram showing the location of the variable AGN candidates. Sources belonging to the \gaia-CRF4 sample are shown in blue, while CANOE2 objects are marked in grey. The positions of the blazars in the BZCAT catalogue, RR Lyrae, and Cepheids stars are also indicated together with the new AGN candidates. The different populations occupy distinct regions of the colour--colour plane, with blazars tracing the characteristic \wise blazar strip.}
\label{color_WISE}
\end{figure}

Infrared data have often been used to classify objects, in particular AGNs \citep[see e.g.][and references therein]{assef2018}.
The most important all-sky survey in the infrared was performed by \wise, which was launched in 2009.
We considered the AllWISE catalogue available at the NASA/IPAC infrared science archive\footnote{\url{ https://irsa.ipac.caltech.edu/}} (IRSA). We searched for the infrared counterparts of the GLEAN2 sources with $S/N>3$ in the three bands $W1$, $W2$, and $W3$, finding 1\,371\,525 sources within a cross-match radius of 3 arcsec.
Fig.~\ref{color_WISE} shows the GLEAN2 sources in the \wise colour-colour diagram together with various types of stars from \gaia DR4 catalogues \citep{eyer2026,clementini2026,distefano2026,ripepi2026}.

Most of the CANOE2 sources occupy the parameter space where the \gaia-CRF4 sources lie. In particular, only 546 CANOE2 objects ($\sim 0.4\%$) have $W2-W3 < 1$,  and 4 166 ($\sim 3\%$) have $W1-W2 < 0.2$, i.e. they lie in a region that is also populated by stars of different types.
However, this does not mean that they are all contaminants because some of these may be blazars along the `\wise blazar strip' \citep{massaro2011}, the region of the colour-colour diagram that includes objects with an important contribution from their host galaxy \citep[see also][]{raiteri2014}. As for the new candidates, they tend to concentrate around $0.4 \lesssim W1-W2 \lesssim 0.5$ and $2 \lesssim W2-W3 \lesssim 3.5$, with some dragging towards lower values of both colour indices, where other types of objects are found. 

\begin{figure}
\centering
\includegraphics[width=\hsize]{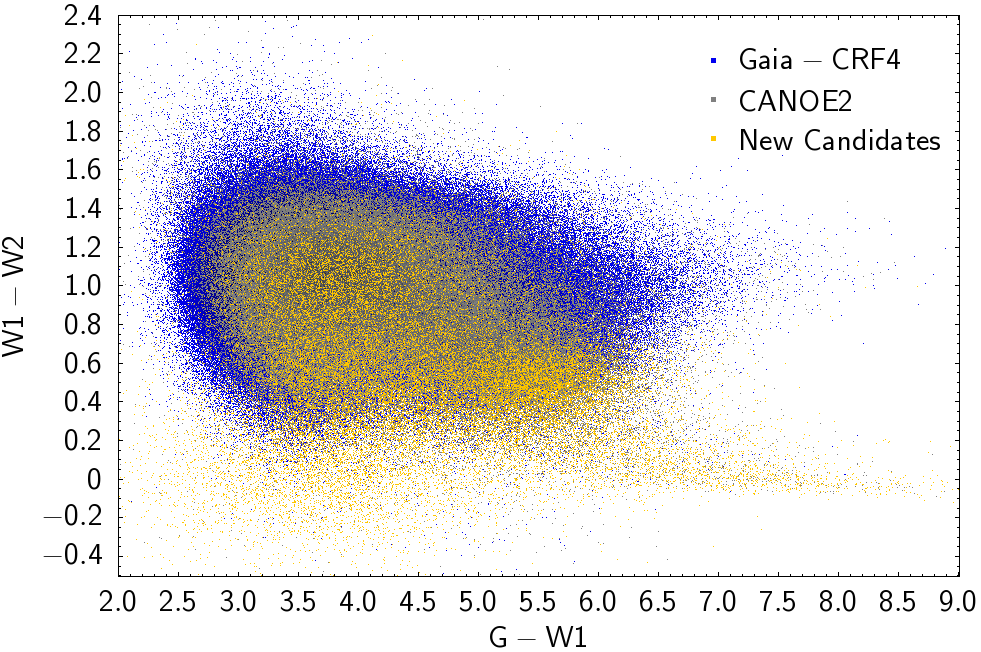}
\caption{Un-WISE colour index $W1-W2$ versus \gaia-unWISE $G-W1$ index for the AGN samples of interest.}
\label{color_UNWISE}
\end{figure}

We also cross-matched our AGN candidates with the UnWISE catalogue \citep{schlafly2019}, containing co-adds of the \wise images in the $W1$ and $W2$ bands. With the same cross-match radius of 3 arcsec as before, we found 1\,889\,068 infrared counterparts with S/N>3.
Fig.~\ref{color_UNWISE} shows the $W1-W2$ infrared colour versus the \gaia-unWISE $G-W1$ index.
Most new candidates share the same region as the \gaia-CRF4 sources. However, there is a blob of new candidates in a boundary region centred on $W1-W2 \sim 0.5$ and $G-W1 \sim 5.5$ and a tail with $W1-W2 \sim 0$ extending towards high $G-W1$ values. This tail contains objects that are bright in the mid-infrared and faint in the optical band. A similar tail was found by \citet{salvato2022}, who identified these sources as possibly inactive galaxies and/or mildly obscured AGNs. 
We note that the new candidates belonging to the blobs in Fig.~\ref{color_2mass} and \ref{color_2mass_g} are now mostly distributed in the blob and tail of Fig.~\ref{color_UNWISE}. A comparison with the results of \citet{salvato2022} seems to exclude a Galactic origin for these sources.

\subsection{Radio properties}
\begin{figure}
\centering
\includegraphics[width=\hsize]{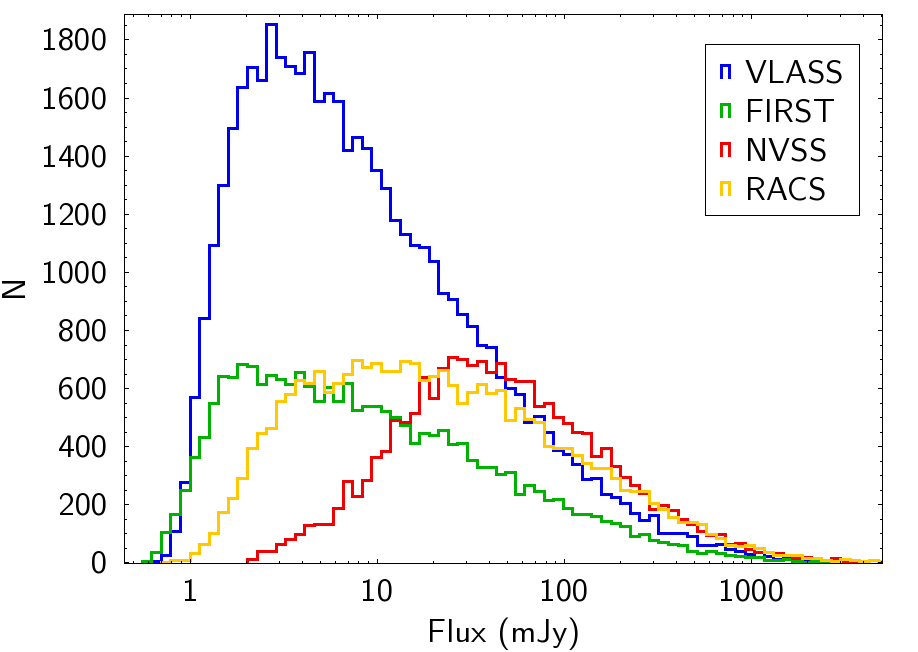}
\caption{Radio flux densities (mJy) of the GLEAN2 counterparts identified in the VLASS (blue), FIRST (green), NVSS (red), and RACS (mustard) radio catalogues.}
\label{flusso_radio}
\end{figure}

A fraction of AGNs are radio-loud, so we cross-matched the GLEAN2 sample with the main radio surveys: the Faint Images of the Radio Sky at Twenty-Centimeters \citep[FIRST;][]{gordon2021}, the Very Large Array Sky Survey \citep[VLASS;][]{lacy2020}, the NRAO Very Large Array Sky Survey \citep[NVSS;][]{condon1998}, and the Rapid ASKAP Continuum Survey \citep[RACS;][]{mcconnell2020}.
The first three surveys mostly cover the northern sky, with VLASS and NVSS extending down to declinations of $-40^{\circ}$, while RACS covers the southern sky, reaching declinations of $\sim +30^{\circ}$.
The cross-match was performed with a 1.5 arcsec radius. For each survey, Table~\ref{tab:radio} gives the observing band (Column 2), the sky coverage (in percentage; Column 3), the number of sources in the corresponding catalogue (Column 4), and the number of non-spurious objects in the radio catalogues with an optical counterpart in the GLEAN2 sample (Column 5). To select non-spurious sources in VLASS, we included only objects with quality flag=0, while in FIRST we selected sources with a Sidelobe\_Prob between 0 and 0.05.
The distributions of radio flux densities for the GLEAN2 sources in the four catalogues are displayed in Fig.~\ref{flusso_radio}.

\begin{table}
\caption{Results of the cross-match between the GLEAN2 sources and radio catalogues}\label{tab:probability}
\label{tab:radio}
\centering
\begin{tabular}{lccrr} 
\hline\hline             
Name & Band (GHz) & Sky  (\%) & $N_{\rm cat}$ & $N_{\rm cross}$ \\ 

\hline
FIRST & 1.4 & 25.6 & 946\,432 & 20\,955 \\ 
VLASS & 3.0 & 82 & 3\,347\,423 & 48\,610  \\ 
NVSS & 1.4 & 82 & 1\,773\,484 & 18\,221 \\ 
RACS & 0.888 & 83 & 2\,297\,596 & 24\,469\\
\hline
\end{tabular}
\end{table}

\begin{figure}
\centering
\includegraphics[width=\hsize]{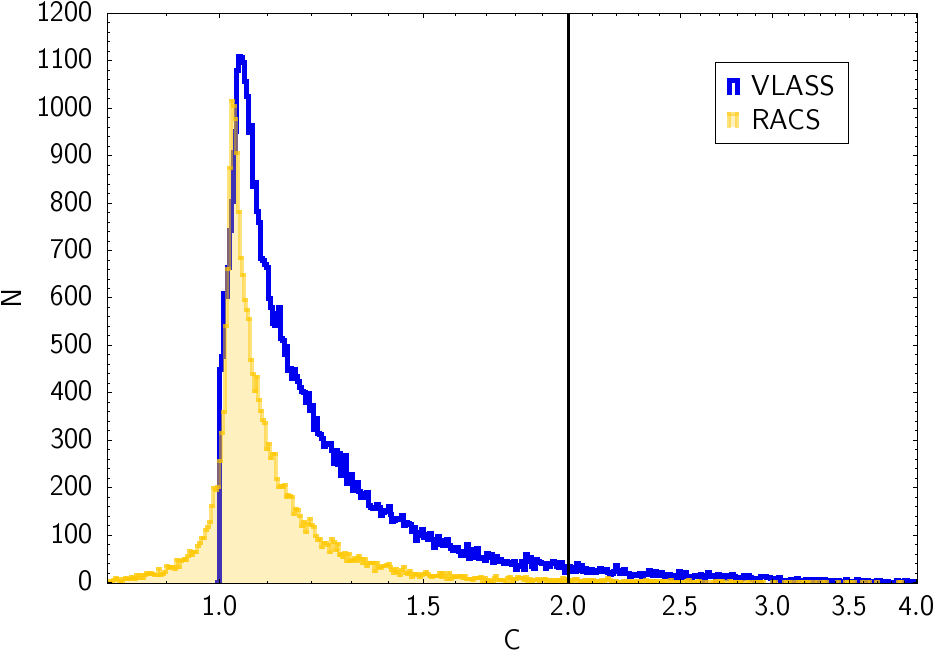}
\caption{Radio compactness of the sources in the GLEAN2 sample with radio counterparts in the VLASS (blue) and RACS (mustard) catalogues.}
\label{compact}
\end{figure}

By considering the peak and the integrated flux values in the VLASS and RACS catalogues, we calculated a compactness parameter $C=F_{\rm total}/F_{\rm peak}$ \citep{itoh2020}. The distribution of $C$ for the GLEAN2 sources with a radio counterpart in the above two catalogues is shown in Fig.~\ref{compact}. More than 95\% of the sources in VLASS and 99\% in RACS have $C \le 2$, which means a compact morphology, as expected for variable radio sources.

\begin{figure}
\centering
\includegraphics[width=\hsize]{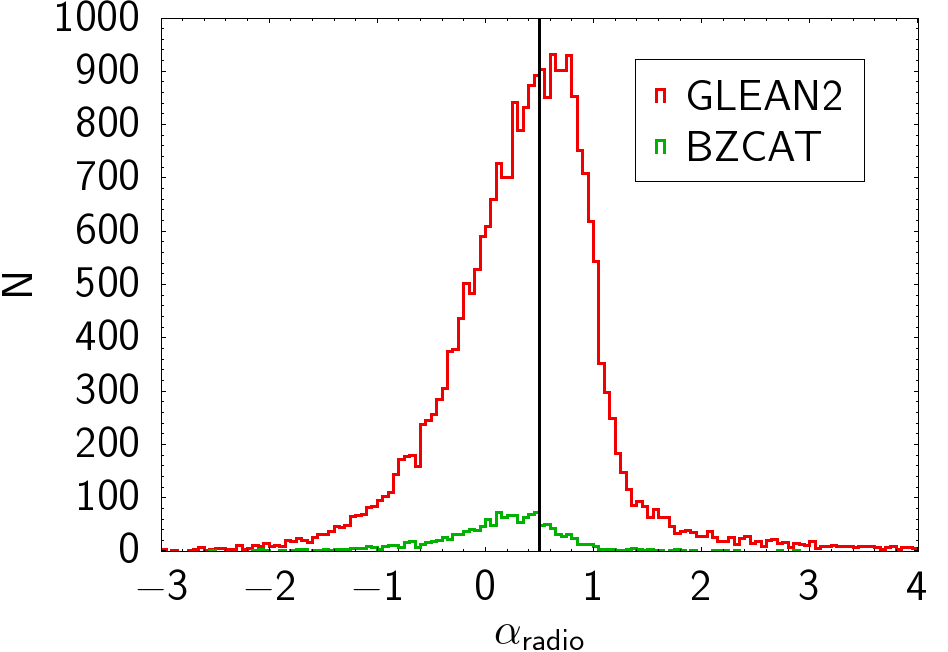}
\caption{Distribution of the radio spectral index between 1.4 and 3.0 GHz for the 25~820 GLEAN2 variable AGNs with radio counterparts at both frequencies (red). The subsample of 1~430 sources classified as confirmed blazars in the BZCAT catalogue is shown in green. The vertical line at $\alpha = 0.5$ marks the conventional boundary between flat- and steep-spectrum radio sources.}
\label{indice_radio}
\end{figure}

We calculated the radio spectral index $\alpha_{\rm radio}$, assuming a power-law spectral shape $F_\nu \propto \nu^{-\alpha}$, by combining 3 GHz data from VLASS with 1.4 GHz data from NVSS and FIRST. This was possible for 25\,820 objects.\footnote{We note that there are 14\,833 GLEAN2 sources that are in both the VLASS and the RACS catalogues, but 10\,012 of them are included in the sample of 25\,820 objects for which the radio spectral index is calculated using VLASS together with NVSS and FIRST data.} 
The resulting $\alpha_{\rm radio}$ is shown in Fig.~\ref{indice_radio}. About 55\% of the sources have a flat radio spectrum ($\alpha_{\rm radio} < 0.5$), which is typical of blazars. However, as the figure shows, there are many blazars ($\sim 23\%$ in BZCAT) that have a higher value, which is likely the consequence of a variability bias that is due to the fact that the measurements at the two radio frequencies were not simultaneous.

\begin{figure}
\centering
\includegraphics[width=\hsize]{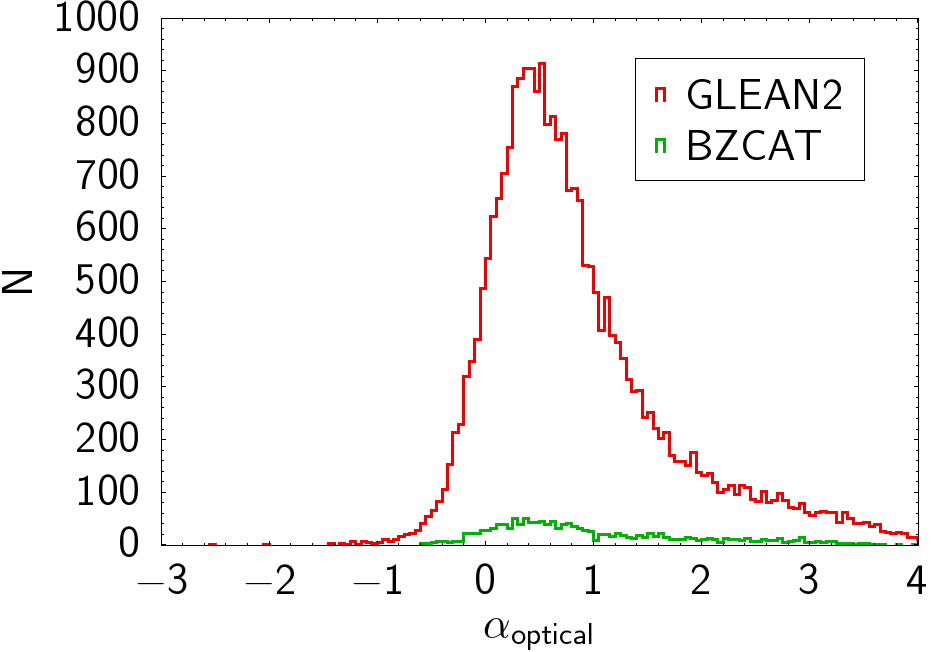}
\caption{Optical spectral-index distribution for the GLEAN2 variable AGNs (red) and for the BZCAT blazars (green).}
\label{index_ottico}
\end{figure}

To assess how many sources are radio-loud, we calculated the radio-loudness parameter $\rm RL=F_{\rm 5 GHz}/F_B$, where $F_{\rm 5 GHz}$ is the flux density at 5 GHz, calculated starting from the 3 GHz flux by VLASS and applying the radio spectral index $\alpha_{\rm radio}$.
The term $F_B$ is the flux density in the optical $B$ band, estimated by assuming that a power-law is a good description of the optical spectrum as well. For its calculation, we started by converting magnitudes from the \gaia to the Bessell's passbands \citep{bessell1998} according to the laws published by \citet{riello2021}, and then we corrected them for Galactic reddening following the prescriptions by \citet{schlafly2011}, where the $E(B-V)$ values were downloaded from IRSA/IPAC. From the extinction-corrected $V$ and $R$ magnitudes, we derived the optical spectral index (see Fig. \ref{index_ottico}) and finally the flux densities in the $B$ band.

\begin{figure}
\centering
\includegraphics[width=\hsize]{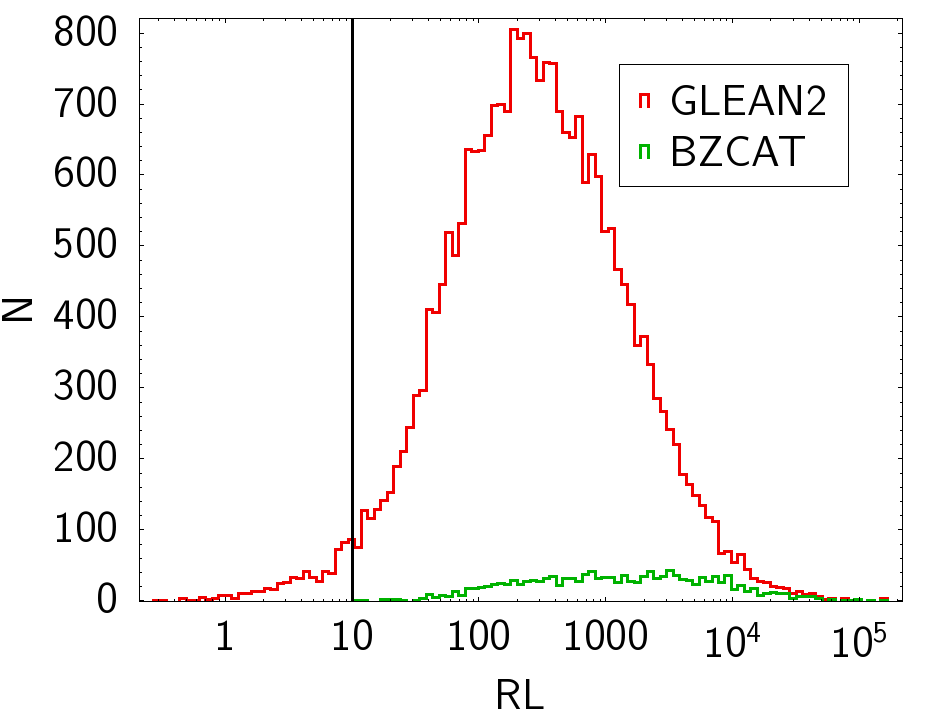}
\caption{Distribution of the radio-loudness parameter $RL$ for the GLEAN2 variable AGNs. The vertical line marks the conventional threshold of $\rm RL = 10$, above which sources are classified as ‘radio-loud’.}
\label{fig:RL}
\end{figure}

Almost 98\% of the GLEAN2 sources for which RL could be estimated have a value greater than ten (see Fig. \ref{fig:RL}), which means that they are radio-loud.
This confirms the result found in Paper I.
Note that there are four blazars in BZCAT that result not to be radio-loud, but this again could be due to a variability bias.

\subsection{eROSITA}

To identify the X-ray counterparts of the GLEAN2 sources, we performed a cross-match with the eROSITA X-ray source catalogue from Data Release 2, which includes three complete scans of the sky \citep[eRASS:3,][]{ramos2026}. The catalogue covers the western Galactic hemisphere.
The combination of optical variability and X-ray emission provides a powerful approach to identify and characterise AGN candidates. In this context, eROSITA offers a homogeneous and sensitive X-ray survey that represents a valuable complement to large optical surveys.

\begin{figure}
\centering
\includegraphics[width=\hsize]{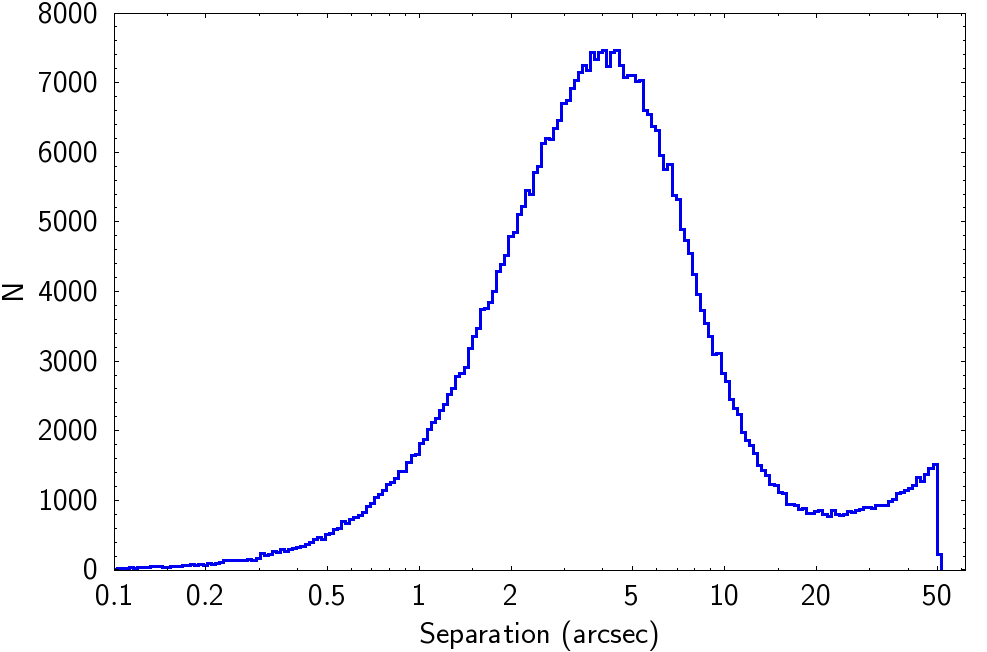}
\caption{Distribution of the separation between the GLEAN2 sources and their candidate X-ray counterparts in the Main general eRASS:3 catalogue.}
\label{fig:radius}
\end{figure}

\begin{figure}
\centering
\includegraphics[width=\hsize]{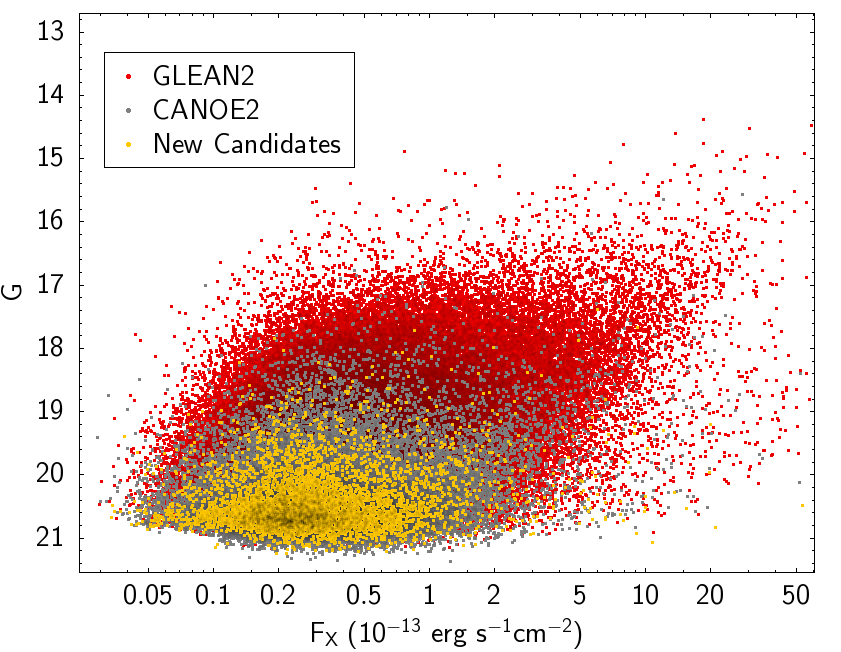}
\caption{Optical \gmag magnitude as a function of X-ray flux ($F_{\text{X}}$ for the cross-match between the GLEAN2 and the eRASS:3 Main general catalogue. Red dots represent the GLEAN2 sample, blue dots highlight the CANOE2 sample, and mustard dots indicate the subsample of New Candidates.}
\label{ero}
\end{figure}

We explored the association between the GLEAN2 candidates and the eRASS:3 sources in the main general catalogue using a 20 arcsec matching radius. This is the radius where the distribution of matched sources shows a minimum (see Fig.~\ref{fig:radius}); associations with larger separations are likely spurious.
The cross-match produced 443\,682 unique optical/X-ray identifications. Among these matches,  57\,202 sources belong to CANOE2, while  5\,405 objects are in the New Candidates sample.
Figure~\ref{ero} shows the $G$ magnitude versus X-ray flux for the cross-matched sources, where the X-ray flux ($F_{\mathrm{X}}$) is expressed in units of $10^{-13}\ \mathrm{erg \, s^{-1} \, cm^{-2}}$. The GLEAN2 sample spans a broad range of optical magnitudes ($G \sim 15-21$) and X-ray fluxes, with a larger fraction of sources located towards faint values. The CANOE2 counterparts cover a predominantly fainter optical regime ($G \gtrsim 18$), while the newly identified candidates are mainly concentrated at the faint optical end ($G \gtrsim 19$) and lower X-ray fluxes ($F_{\mathrm{X}} \lesssim 2 \times 10^{-13}\ \mathrm{erg \, s^{-1} \, cm^{-2}}$).

\begin{figure}
\centering
\includegraphics[width=\hsize]{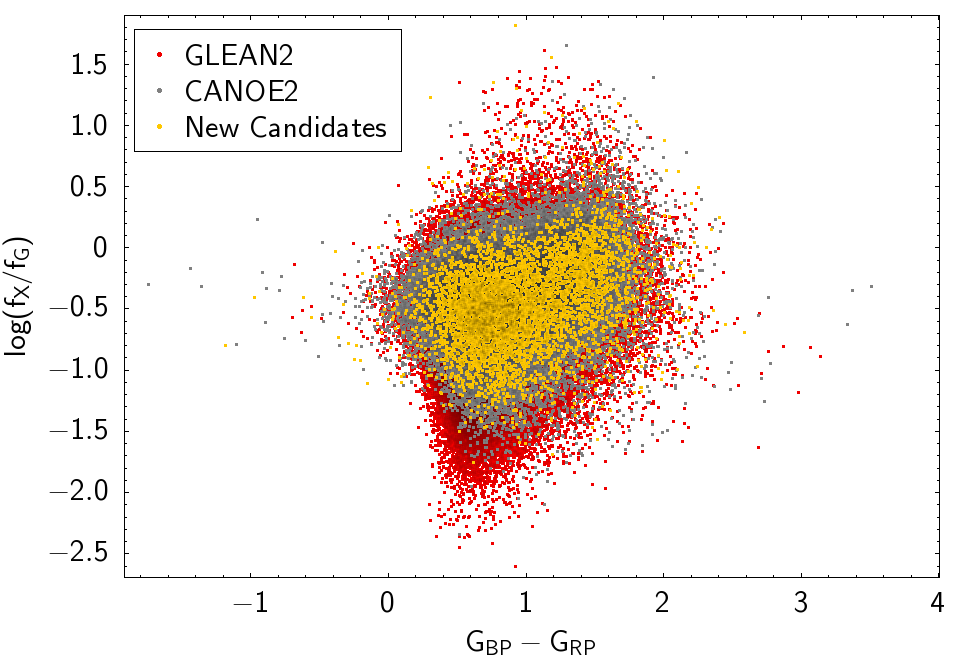}
\caption{Ratio between the X-ray and optical \gmag fluxes as a function of the \gbp$-$\grp colour for the GLEAN2, CANOE2, and New Candidates samples.}
\label{fig:xo}
\end{figure}

Finally, we show the ratio between the X-ray and \gmag fluxes as a function of the optical \gbp$-$\grp colour in Fig.~\ref{fig:xo}. By comparing this figure with Figure 2 of \citet{schwope2024}, we were able to conclude that the GLEAN sources, and especially those in the CANOE2 and New Candidates samples, cover the region of high X-ray-to-optical flux ratios where AGNs are expected to be.

\section{Discussion and conclusions}

We have presented the second \gaia catalogue of variable AGNs selected by means of \gaia DR4 data only. It is named GLEAN2, contains 1\,966\,371 sources, and has a completeness of about 89\% with respect to the \gaia-CRF4 sample that was used as a reference for its selection.
Inside GLEAN2, 317\,494 sources are not included in the \gaia-CRF4 sample and constitute the CANOE2 sample; among them, 71\,686 are not present in any of the main AGN catalogues examined and are likely new variable AGN candidates. These new sources are in general fainter than the \gaia-CRF4 ones.
For all the GLEAN2 sources, the vari\_agn table available in \gaia DR4 includes the values of four mandatory parameters used in our analysis and 20 additional variability parameters that are commonly used for machine learning applications. They are described in Appendix \ref{sec:vp}. 

A lower limit to the purity of the GLEAN2 sample can be set at 84\% by assuming that all new candidates are contaminants, while if we consider the presence of a source in at least two catalogues with different selection criteria as an indication of a genuine AGN nature, the purity can be as high as 96\%. Therefore, we can claim that the purity of our catalogue is about 90\%.

Our selection procedure followed the one already adopted in Paper I for the first \gaia catalogue of AGNs. Important improvements include the requirement of a better sampling (20 epochs instead of 20 FoV transits) in the \gmag band in order to better determine the variability properties. Moreover, we eliminated the cut on colour indices because it was not very effective and also eliminated interesting sources \citep[e.g.~some images of lensed quasars, see][]{raiteri2026}. Important selection steps based on variability can now benefit from the much longer temporal base, 66 months instead of 34, and improved photometric and astrometric quality of the \gaia DR4 data.

We investigated some properties of the selected sources based on \gaia data, such as the distribution in magnitude, showing that we unveiled a population of very faint sources. The \gaia colour indices allowed us to validate the selection procedure and confirm that they share the same colour behaviour as the \gaia-CRF4 sources. Further validations came from the distribution of the sources in the sky, which leaves most of the Galactic plane and Magellanic Clouds free, and from the distributions of parallaxes and proper motions, which follow those of the \gaia-CRF4 sample. 
We also showed that for some bright objects, the \gaia low-resolution spectra can provide interesting information.

Finally, we explored the broadband multi-wavelength properties of the samples using external catalogues.
The colour indices built with near-infrared data from 2MASS and with infrared data from \wise are largely compatible with the colour indices obtained for the \gaia-CRF4 objects.
All of the above results support an AGN nature of our selected sources and suggest that the contamination of the sample must indeed be small.

In particular, one may wonder whether our sample contains passive galaxies that appear to be variable because of the \gaia scanning law. Although we cannot exclude some contamination from these sources, we believe that most of them were removed by setting a cut in the parameter that quantifies the degree of correlation with the scanning angle and in the RUWE values. 
Moreover, we cross-matched the GLEAN2 sample with the \gaia DR4 table of galaxy candidates and found only 41\,525 objects in common ($\sim 2\%$), but they may still be galaxies containing an AGN in their cores. Of these objects, 20\,320 are in the CANOE2 sample, and 4\,880 are new candidates.

Finally, we explored the radio and X-ray properties of our variable AGNs.
Most of our sources with a radio counterpart have a compact radio morphology and are radio-loud. Cross-matching with the eROSITA catalogue eRASS:3 showed that the CANOE2 and our new candidates especially  are mostly faint sources not only in the optical but also in X-rays.


\begin{acknowledgements}
CMR ad MIC acknowledge financial support from the INAF Fundamental Research Funding Call 2023 (PI: Raiteri).
This research has made use of the Astrophysics Data System, funded by NASA under Cooperative Agreement 80NSSC21M0056, and of the Tool for OPerations on Catalogues And Tables (TOPCAT) software \citep{taylor2005}.
      This publication makes use of data products from the Wide-field Infrared Survey Explorer, which is a joint project of the University of California, Los Angeles, and the Jet Propulsion Laboratory/California Institute of Technology, and NEOWISE, which is a project of the Jet Propulsion Laboratory/California Institute of Technology. WISE and NEOWISE are funded by the National Aeronautics and Space Administration.
      This work presents results from the European Space Agency (ESA) space mission {\it Gaia}. {\it Gaia} data are being processed by the {\it Gaia} Data Processing and Analysis Consortium (DPAC). Funding for the DPAC is provided by national institutions, in particular the institutions participating in the {\it Gaia} Multilateral Agreement (MLA). The {\it Gaia} mission website is \url{https://www.cosmos.esa.int/gaia}. The {\it Gaia} archive website is \url{https://archives.esac.esa.int/gaia}. The detailed list of acknowledgements for the {\it Gaia} mission and data processing can be found in \citet{DR4-DPACP-297} and at \url{https://gea.esac.esa.int/archive/documentation/GDR4/Miscellaneous/sec_acknowl}. Instructions for how to acknowledge the use of {\it Gaia} data are given at \url{https://www.cosmos.esa.int/web/gaia-users/credits}.
\end{acknowledgements}

\bibliographystyle{bibtex/aa} 
\bibliography{bibtex/agn} 

\begin{appendix}
  \nolinenumbers

\section{Summary of the steps undertaken to select the variable AGN sample}

\begin{figure}
\centering
\includegraphics[width=\hsize]{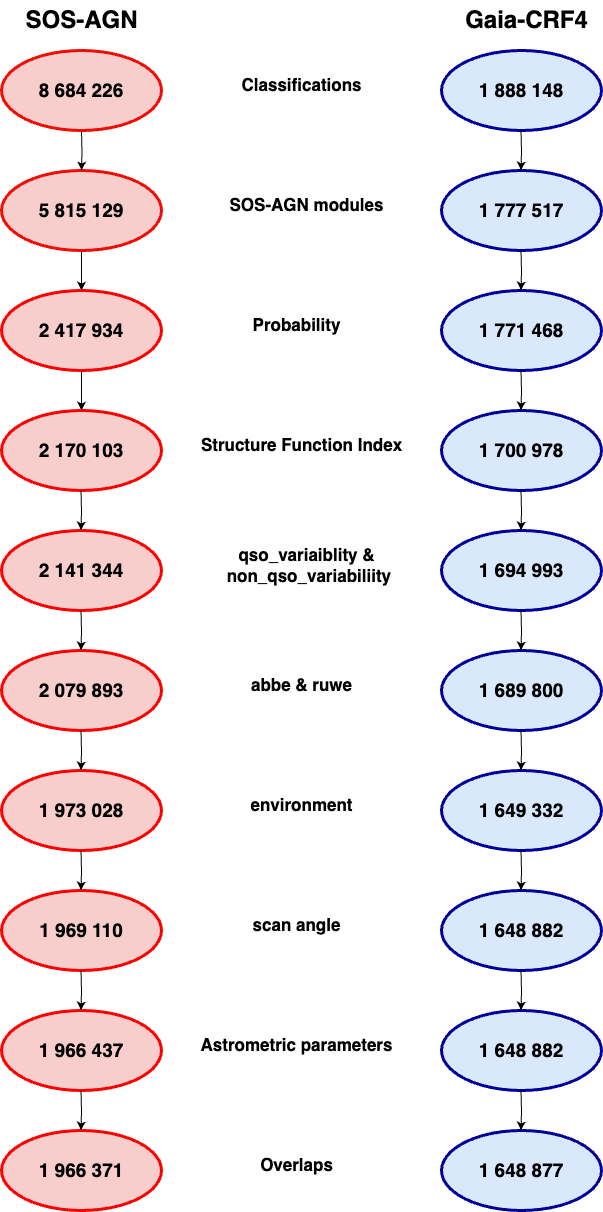}
\caption{Sequence of filters applied to select the variable AGN sample GLEAN2. For each step, the number of objects surviving in both the SOS-AGN and in the reference \gaia-CRF4 samples is specified.}
\label{fig:flow_chart}
\end{figure}

\section{Variability parameters}
\label{sec:vp}

\subsection{\texttt{beyond1std}}

The \texttt{beyond1std} metric measures the fraction of observations that lie more than one standard deviation from the weighted mean.

\begin{equation}
\texttt{beyond1std} = \frac{1}{N} \sum_{i=1}^{N} \delta_i,
\end{equation}
where
\begin{equation*}
\delta_i =
\begin{cases}
1 & \text{if } |x_i - \bar{x}_w| > 1 \sigma \\
0 & \text{otherwise}
\end{cases}.
\end{equation*}
The terms in the above equations are as follows:
\begin{itemize}
    \item \( x_i \) represents the observed magnitudes,
    \item \( \bar{x}_w \) is the mean of the magnitudes weighted by the photometric errors $s_i$: $\bar{x}_w = {{\sum_{i=0}^N x_i/(s_i)^2} \over {\sum_{i=0}^N(1/s_i)^2}}$,
    \item \( \sigma \) is the standard deviation of the magnitudes, and
    \item \( N \) is the total number of observations.
\end{itemize}

Equivalently, it counts how many values fall outside the interval \([ \bar{x}_w - 1 \sigma, \bar{x}_w + 1 \sigma ]\), normalised by the total number of observations.

\subsection{\texttt{ratio\_mid20}}

The Percentile \texttt{ratio\_mid20} is a statistical feature that measures the spread of the middle 20\% of a distribution, normalised by the inter-percentile range between the 5\textsuperscript{th} and 95\textsuperscript{th} percentiles. \\
Then the feature is defined as

\begin{equation}
\texttt{ratio\_mid20} = \frac{F_{60}(x) - F_{40}(x)}{F_{95}(x) - F_{5}(x)},
\end{equation}

where \( F_{60}(x) \) and \( F_{40}(x) \) are the 60th and 40th flux percentiles, respectively, and \( F_{95}(x) \) and \( F_{5}(x) \) define the range of central variability. This ratio captures the relative concentration of values in the center of the distribution.

\subsection{\texttt{ratio\_mid35}}

This variability feature is computed using fluxes and is defined as the ratio between the inter-percentile range from the 67.5\textsuperscript{th} to the 32.5\textsuperscript{th} percentiles and the full range between the 95\textsuperscript{th} and 5\textsuperscript{th} percentiles:

\begin{equation}
\texttt{ratio\_mid35} = \frac{F_{67.5}(x) - F_{32.5}(x)}{F_{95}(x) - F_{5}(x)},
\end{equation}

where \( F_y \) denotes the flux at the \( y \) percentile.

\subsection{\texttt{ratio\_mid50}}

This feature quantifies the central concentration of the flux distribution. It is defined as the ratio between the interquartile range (75\textsuperscript{th} percentile minus 25\textsuperscript{th} percentile) and the full range between the 95\textsuperscript{th} and 5\textsuperscript{th} percentiles:

\begin{equation}
\texttt{ratio\_mid50} = \frac{F_{75}(x) - F_{25}(x)}{F_{95}(x) - F_{5}(x)},
\end{equation}

where \( F_y \) denotes the flux at the \( y \) percentile.\\

The \texttt{ratio\_mid50} quantifies how concentrated the magnitudes are in the central part of the distribution. A high value indicates that the majority of the measurements lie close to the median, meaning the distribution is more centrally peaked. Conversely, a low value suggests that the fluxes are more spread out towards the tails of the distribution, possibly due to outliers or intrinsic variability.

\subsection{\texttt{ratio\_mid65}}

\texttt{ratio\_mid65} is defined as the ratio of the central 65\% inter-percentile range to the wider 90\% inter-percentile range of the flux distribution (Richards et al. 2011, ApJ, 733, 10R). It is computed as

\begin{equation}
\texttt{ratio\_mid65} = \frac{F_{82.5}(x) - F_{17.5}(x)}{F_{95}(x) - F_{5}(x)},
\end{equation}

where $F_{y}$ is the $y^\text{th}$ percentile of the flux values.\\

This parameter measures how concentrated the central portion of the light curve is relative to the broader distribution. A high \texttt{ratio\_mid65} suggests that the light curve has most of its variability within the central bulk of data. A low value indicates relatively broader tails or outliers, suggesting higher variability.

\subsection{\texttt{ratio\_mid80}}

\texttt{ratio\_mid80} is defined as the ratio of the inter-percentile range between the 10th and 90th percentiles to the range between the 5th and 95th percentiles (Richards et al. 2011, ApJ, 733, 10R). It is computed as

\begin{equation}
\texttt{ratio\_mid80} = \frac{F_{90}(x) - F_{10}(x)}{F_{95}(x) - F_{5}(x)},
\end{equation}

where $F_{y}$ is the $y^\text{th}$ percentile of the flux distribution.\\

This metric quantifies how much of the variability is concentrated in the central 80\% of the distribution compared to the broader 90\% range. 

\subsection{\texttt{linear\_trend}}

\texttt{linear\_trend} is a measure of the overall slope of a light curve, representing the long-term brightness evolution of the observed object. It is calculated by fitting a straight line (via least squares regression) to the time-magnitude data and extracting the slope of this line.\\

In the case of magnitudes, which are inversely related to brightness, a positive slope corresponds to dimming, and a negative slope indicates brightening over time.\\

\subsection{\texttt{max\_slope}}

The \texttt{max\_slope} is defined as the maximum absolute magnitude slope between consecutive values in a light curve. 

Given a time series of magnitude measurements $(t_i, x_i)$, 

the \texttt{max\_slope} is calculated as

\begin{equation}
\texttt{max\_slope} = \max_{i} \left| \frac{x_{i+1} - x_i}{t_{i+1} - t_i} \right|.
\end{equation}

\begin{figure}
\centering
\includegraphics[width=\hsize]{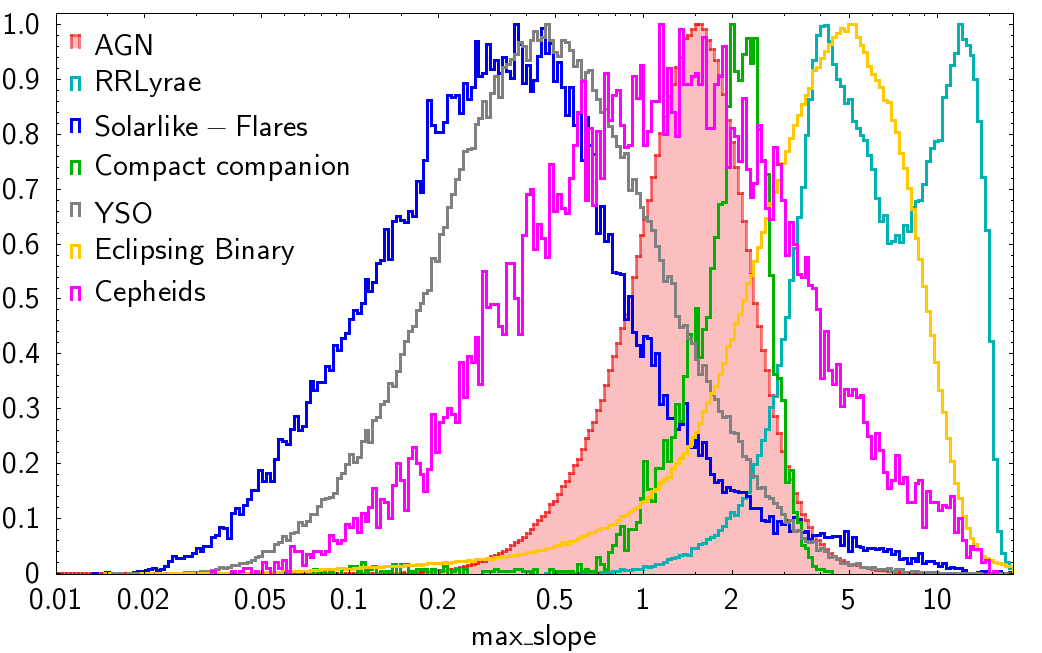}
\caption{Distributions of the \texttt{max\_slope} values for various classes of objects, showing that AGNs are characterised by intermediate values. Data for this plot have been obtained from the corresponding \gaia DR4 catalogues \citep{clementini2026, distefano2026, pawlak2026,audard2026a, holl2026, ripepi2026}}. 
\label{fig:maxslope}
\end{figure}

Fig. \ref{fig:maxslope} shows the distributions of values of this parameter for various classes of objects. The peak of the AGN distribution corresponds to intermediate values.

\subsection{\texttt{fraction\_obs\_near\_median\_mag}}

\texttt{fraction\_obs\_near\_median\_mag} is the fraction (between 0 and 1) of photometric data points that do not differ more than one tenth of the whole light curve magnitude range from the median magnitude. This metric captures how concentrated the data are around the median and can be useful for identifying the variability strength.

The \texttt{fraction\_obs\_near\_median\_mag} is defined as

\begin{equation}
\texttt{fraction\_obs\_near\_median\_mag}
= \frac{1}{N} \sum_{i=1}^{N} \delta_i,
\end{equation}

where:

\begin{equation*}
\delta_i =
\begin{cases}
1, & \text{if } |x_i - x_{\rm med}| < \frac{A}{10},\\
0, & \text{otherwise}.
\end{cases}
\end{equation*}
Here, $x_i$ is the $i$-th observed magnitude, $x_{\rm med}$ is the median of all magnitudes, $A = x_{\rm max} - x_{\rm min}$ is the magnitude range of the light curve, and $N$ is the total number of observations.

\subsection{\texttt{pair\_slope\_trend}}

\texttt{pair\_slope\_trend} quantifies the asymmetry in brightness trends of a light curve by computing the difference between the number of consecutive magnitude pairs that show decreasing and increasing trends, normalised by the total number of such pairs. Since magnitudes are inversely proportional to brightness, a negative slope in magnitude implies an increase in brightness.\\

Mathematically, it is given by

\begin{equation}
\texttt{pair\_slope\_trend} = \frac{N_{\text{dec}} - N_{\text{inc}}}{N_{\text{pairs}}},
\end{equation}

where:
\begin{itemize}
    \item \( N_{\text{dec}} \) is the number of pairs with a decrease (i.e. \( x_{i+1} < x_i \), which means the source brightened),
    \item \( N_{\text{inc}} \) is the number of pairs with an increase (i.e. \( x_{i+1} > x_i \), which means the source dimmed),
    \item \( N_{\text{pairs}} = N - 1 \), where \( N \) is the total number of magnitude measurements.
\end{itemize}

\subsection{\texttt{max\_deviation\_over\_median\_mag}}

\texttt{max\_deviation\_over\_median\_mag} is a variability metric that quantifies the largest fractional deviation of a light curve magnitude from its median value. 

\begin{equation}
\texttt{max\_deviation\_over\_median\_mag} = \frac{\max \left( |x_i - x_{\mathrm{med}}| \right)}{x_{\mathrm{med}}},
\end{equation}

where $x_i$ is the $i$-th observed magnitude and $x_{\rm med}$ is the median magnitude of the light curve.

\subsection{\texttt{stetson\_k}}

The \texttt{stetson\_k} index is a robust variability statistic introduced by Stetson (1996) and adopted in various time-domain astronomical analyses, such as in Richards et al. (2011). It quantifies the kurtosis of the distribution of standardized residuals of the observed magnitudes with respect to a weighted mean.\\

Given a time series of \(N\) magnitude measurements \(x_i\), each with its associated photometric uncertainty \(s_i\), and weighted mean magnitude $\bar{x}_w$,
the normalised residuals \(z_i\) for each observation are

\begin{equation}
z_i = \sqrt{\frac{N}{N - 1}} \cdot \frac{x_i - \bar{x}_w}{s_i}.
\end{equation}

The \texttt{stetson\_k} index is then defined as

\begin{equation}
\texttt{stetson\_k} = \frac{1}{\sqrt{N}} \cdot \frac{\sum_{i=1}^{N} |z_i|}{\sqrt{\sum_{i=1}^{N} z_i^2}}.
\end{equation}

The \texttt{stetson\_k} index is sensitive to non-Gaussian structure in the distribution of residuals. Values significantly greater than 1 indicate strong variability, while a value near 0.798 (expected for a Gaussian distribution) indicates randomness without excess variability.

\subsection{\texttt{mean\_variance}}

The \texttt{mean\_variance} is a simple variability index defined as the ratio between the standard deviation and the mean of the magnitudes in a light curve. 

\begin{equation}
\texttt{mean\_variance} = \frac{\sigma}{\bar{x}}
\end{equation}

where
\(\sigma\) is the standard deviation of the magnitudes, and
\(\bar{x}\) is the mean magnitude.

\subsection{\texttt{stetson\_l}}

The \texttt{stetson\_l} index is a statistical measure designed to detect variable sources in photometric time-series data. It combines two other metrics, $J$ and \texttt{stetson\_k}, to quantify both the correlation between temporally close measurements and the shape (peakedness) of the residual distribution. A higher \texttt{stetson\_l} value typically indicates stronger and more consistent variability.\\

The \texttt{stetson\_l} index is defined as

\begin{equation}
\texttt{stetson\_l} = \frac{J \cdot \texttt{stetson\_k}}{0.798}
\end{equation}

where the Stetson's J statistics corresponds to the \texttt{stetson\_mag\_g\_fov} given in the \texttt{vari\_summary}.
The constant 0.798 ensures that $\texttt{stetson\_l} \approx 1$ for purely Gaussian noise with no intrinsic variability.

\subsection{\texttt{range\_cumulative\_sum}}

The \texttt{range\_cumulative\_sum} is a time-domain variability statistic designed to capture systematic deviations from the mean of a time series. It was first proposed by Ellaway (1978) in the context of analyzing peristimulus time histograms.\\

The normalised cumulative sum $\zeta_i$ at index $i$ is defined as

\begin{equation}
\zeta_i = \frac{1}{N \cdot \sigma} \sum_{j=1}^{i} (x_j - \bar{x})
\end{equation}

Then, the Range of the Cumulative Sum is computed as

\begin{equation}
\mathrm{\texttt{range\_cumulative\_sum}} = \max_{1 \leq i \leq N}(\zeta_i) - \min_{1 \leq i \leq N}(\zeta_i)
\end{equation}

The \texttt{range\_cumulative\_sum} value reflects how much the cumulative deviation drifts away from the mean over the time series. A low \texttt{range\_cumulative\_sum} value suggests symmetry and stationarity, while a higher value may indicate a trend, drift, or a structural change in the signal.

\begin{figure}
\centering
\includegraphics[width=\hsize]{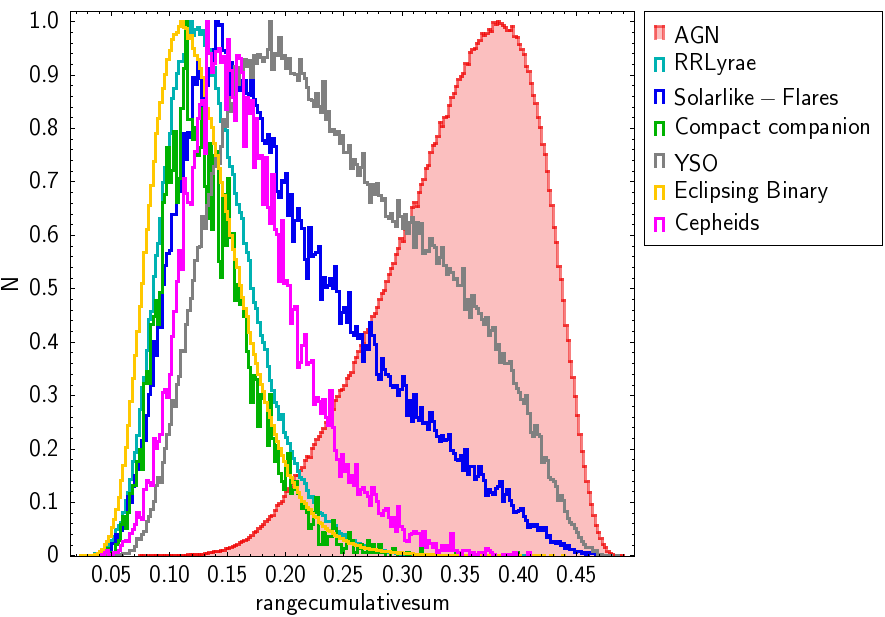}
\caption{Distributions of the \texttt{range\_cumulative\_sum} metrics for various classes of objects, showing that AGNs tend to have larger values of this parameter. As in Fig. \ref{fig:maxslope}, data for this plot have been obtained from the corresponding \gaia DR4 catalogues.}
\label{}
\end{figure}

\subsection{\texttt{trimmed\_range\_over\_median\_flux}}

The \texttt{trimmed\_range\_over\_median\_flux} is a statistical measure used to quantify the spread of a light curve flux distribution. It is defined as the normalised difference between the 95th and 5th percentiles of the fluxes, divided by the median flux. This metric is sensitive to the asymmetry and range of values in the light curve and helps distinguish between variable and non-variable stars. A higher value indicates a wider spread in brightness.
\\

The formula is given by

\begin{equation}
\mathrm{\texttt{trimmed\_range\_over\_median\_flux}} = \frac{F_{95}(x) - F_{5}(x)}{F_{50}(x)}
\end{equation}

where $F_y$ is the $y$th percentile of the flux distribution.

\subsection{\texttt{eta\_e}}

The variability index \texttt{eta\_e} is an extension of the von Neumann index $\eta$ designed to account for irregular time sampling in the light curves. It measures the weighted mean squared difference between consecutive magnitude measurements, normalised by the variance of the complete light curve. The weighting scheme gives greater importance to pairs of observations separated by shorter time intervals.

The index is defined as

\begin{equation}
\texttt{eta\_e} = \frac{1}{\sigma^2} \cdot \frac{\sum_{i=1}^{N-1} w_i (x_{i+1} - x_i)^2}{\sum_{i=1}^{N-1} w_i}
\end{equation}

where:

\begin{itemize}
    \item $x_i$ is the observed magnitude at time $t_i$
    \item $\sigma^2$ is the variance of the magnitudes
    \item $w_i = \frac{1}{(t_{i+1} - t_i)^2}$ is the weight for each pair of observations
\end{itemize}

Higher values of \texttt{eta\_e} indicate larger variations between consecutive observations relative to the overall variance, while lower values correspond to smoother or less variable light curves.

\subsection{\texttt{anderson\_darling}}

The Anderson-Darling test (Stephens1974) is used to test if a data sample comes from a population with a specific distribution. 
It is a modification of the Kolmogorov-Smirnov (K-S) test and gives more weight to the tails than does the K-S test.

Given a sample of size $n$, sorted in ascending order as $X_{(1)} \leq X_{(2)} \leq \dots \leq X_{(n)}$, and the cumulative distribution function (CDF) $F$ of the hypothesized distribution, the Anderson-Darling test statistic $A^2$ is defined as
    
\begin{equation}
A^2 = -n - \frac{1}{n} \sum_{i=1}^n (2i - 1) \left[ \ln F\big(X_{(i)}\big) + \ln \big(1 - F\big(X_{(n+1 - i)}\big)\big) \right]
\end{equation}

Since the raw value \( A^2 \) is unbounded and can vary widely, it is often useful to apply a normalisation to facilitate interpretation and use in classification tasks.

A common heuristic transformation is to apply a sigmoid function to map the Anderson-Darling statistic to a value between 0 and 1:

\begin{equation}
\text{score} = \frac{1}{1 + \exp\left(-k \times (A^2 - t)\right)}
\end{equation}

where \( k \) controls the steepness of the sigmoid and \( t \) is a threshold parameter.

This transformation is not part of the original Anderson-Darling test but is introduced as a practical way to interpret the statistic as a soft probability or score indicating deviation from the hypothesized distribution.

The values of \( k \) and \( t \) are usually selected empirically based on the specific application or dataset.
We adopted a normal distribution with parameters $k =10$ and $t=0.3$.

\begin{itemize}
    \item When \( A^2 < t \), the score approaches 0, suggesting that the data are consistent with the distribution.
    \item When \( A^2 > t \), the score approaches 1, indicating strong evidence against the distribution.
\end{itemize}

\subsection{\texttt{g\_skew}}

The \texttt{g\_skew} statistic is a robust, median-based measure of skewness designed to detect asymmetric variations in light curves, particularly abrupt dips or brightenings. It was introduced by Richards et al. (2012) to provide a measure sensitive to changes in the tails of the magnitude distribution while being robust against outliers.\\

Given a sorted set of magnitudes \( x \), and a percentile parameter \( p \) (typically \( p=0.03 \)), the \texttt{g\_skew} is defined as

\begin{equation}
\mathrm{\texttt{g\_skew}} = (x_{\rm med} - x_{\rm med}{[0:p]}) + ( x_{\rm med} - x_{\rm med}{[1-p:1]})
\label{eq:gskew}
\end{equation}

where:

\begin{itemize}
    \item $x_{\rm med}$ is the median of all magnitudes,
    \item $x_{\rm med}{[0:p]}$ is the median of the brightest \(100 \times p\%\) magnitudes,
    \item $x_{\rm med}{[1-p:1]}$ is the median of the faintest \(100 \times p\%\) magnitudes.
\end{itemize}

This statistic highlights the difference between the central tendency and the tails of the magnitude distribution, giving more weight to asymmetries in brightness changes.\\

A negative \texttt{g\_skew} indicates the presence of abrupt dimming events in the light curve, while a positive \texttt{g\_skew} suggests asymmetric brightening.

\subsection{\texttt{half\_range\_g}}

\texttt{half\_range\_g} is defined as half the difference between the median of the brightest 5\% and the median of the faintest 5\% magnitudes in the G-band light curve.\\

This metric is particularly useful for identifying variable sources in astronomical time series data.

\begin{equation}
\texttt{half\_range\_g} = \frac{1}{2} \left( x_{\rm med,95} - x_{\rm med,5} \right)
\end{equation}

where \( x_{\rm med,5} \) is the median of the brightest 5\% values of magnitudes, and \( x_{\rm med,95} \) is the median of the faintest 5\%.\\

This metric was introduced in the context of photometric variability studies by Richards et al. (2011) as a robust alternative to the classical amplitude (i.e. max minus min), which can be sensitive to outliers or noise. By using the median of the tails instead of extremes, the \texttt{half\_range\_g} provides a more stable estimate of the amplitude variation.

\end{appendix}
\end{document}